\documentclass[11pt,a4paper]{article}
\usepackage[margin=23mm]{geometry}
\usepackage[T1]{fontenc}
\usepackage{lmodern,microtype}
\usepackage{amsmath,amssymb,amsthm,mathtools}
\usepackage{needspace}
\usepackage[framemethod=tikz]{mdframed}
\mdfdefinestyle{resultbox}{nobreak=true,backgroundcolor=black!5,linecolor=black!45,linewidth=.5pt,
 innerleftmargin=8pt,innerrightmargin=8pt,innertopmargin=3pt,
 innerbottommargin=4pt,skipabove=8pt,skipbelow=8pt}
\usepackage[hidelinks]{hyperref}
\ifdefined\pdfsuppressptexinfo
\fi
\newtheorem{mainthm}{Theorem}
\newtheorem{theorem}{Theorem}[section]
\newtheorem{proposition}[theorem]{Proposition}
\newtheorem{lemma}[theorem]{Lemma}
\newtheorem{corollary}[theorem]{Corollary}
\newtheorem{question}[theorem]{Question}
\surroundwithmdframed[style=resultbox]{mainthm}
\surroundwithmdframed[style=resultbox]{theorem}
\surroundwithmdframed[style=resultbox]{corollary}
\mdfdefinestyle{supportbox}{nobreak=true,backgroundcolor=black!3,hidealllines=true,
 innerleftmargin=8pt,innerrightmargin=8pt,innertopmargin=3pt,
 innerbottommargin=4pt,skipabove=7pt,skipbelow=7pt}
\surroundwithmdframed[style=supportbox]{lemma}
\surroundwithmdframed[style=supportbox]{proposition}
\DeclareMathOperator{\td}{td}
\newcommand{\cube}{\{-1,1\}^n}
\newcommand{\B}{\mathcal B_n}
\newcommand{\Cvec}{\mathcal C_d}
\DeclareMathOperator{\supp}{supp}
\DeclareMathOperator{\rk}{rank}
\DeclareMathOperator{\spn}{span}
\title{How many Fourier levels determine\\ a random Boolean function?}
\author{Martin Anthony\thanks{Department of Mathematics,
London School of Economics and Political Science.\newline
Email: \href{mailto:m.anthony@lse.ac.uk}{\texttt{m.anthony@lse.ac.uk}}.}}
\date{\vspace{-1.5em}}
\hypersetup{
 pdftitle={How many Fourier levels determine a random Boolean function?},
 pdfauthor={Martin Anthony}, pdfproducer={LaTeX},
 pdfsubject={Boolean determination by low-degree Fourier coefficients}}
\begin{document}
\maketitle

\begin{abstract}
In this paper, we will study how large \(d\) must be for the Fourier
coefficients of degree at most \(d\) to distinguish a Boolean function
from every other Boolean function. We call the least such \(d\) the
\emph{Fourier determination degree} of the function.
Building on the work of Vershynin and of Chen, we show that, for
almost every Boolean function of \(n\) variables, this degree is
\[
 \frac n2-\bigl(\tfrac12+o(1)\bigr)\sqrt{n\ln n}.
\]
Consequently, a prescribed collection of low-degree Fourier coefficients,
comprising a vanishing proportion of all the Fourier coefficients,
suffices to determine almost every Boolean function.
The asymptotic formula, together with a recent result on the threshold
degree of random Boolean functions, shows that, for almost every Boolean function, its
Fourier determination degree is less than its threshold degree by
\((\tfrac12+o(1))\sqrt{n\ln n}\). We also establish doubly exponential
bounds, uniform in \(n\), on both tails of the distribution of the Fourier
determination degree about its median.
\end{abstract}

\smallskip
{\small\noindent\textit{Keywords:} Boolean functions, Chow parameters,
Fourier coefficients, threshold degree.\par
\par}

\section{Introduction}

Suppose that \(A\) is a subset of \(\cube\) and that we are told how
many points there are in \(A\) and what their vector sum is. To what
extent does this information specify \(A\)? In general, this
information is insufficient to determine \(A\). For instance, if
\(A\) consists of a pair of opposite vertices of the cube, then \(A\)
has cardinality 2 and vector sum zero, regardless of which pair of
opposite vertices we choose. Suppose, however, that the points of
\(A\) can be strictly separated from the remaining points of the cube
by a hyperplane. In this case, as we will see shortly, the information
given specifies \(A\) completely. Furthermore, we need not have been
told that \(A\) has this separation property. This is one way of
stating a well-known result of Chow~\cite{Chow}.

Let \(\B\) denote the set of all functions from \(\cube\) to
\(\{-1,1\}\), and let \(N=2^n\). We may specify a subset \(A\) of the
cube by giving the function in \(\B\) which takes the value \(1\)
on \(A\) and \(-1\) elsewhere. For each subset \(S\) of
\([n]=\{1,\ldots,n\}\), let \(\chi_S(x)=\prod_{i\in S}x_i\)
(where \(\chi_\emptyset\) is the constant function~1). Any real-valued
function \(v\) defined on the cube has a Fourier expansion, given by
\[
 v=\sum_{S\subseteq[n]}\widehat v(S)\chi_S,
\]
where
\[
 c_S(v)=N\widehat v(S)=\sum_{x\in\cube}v(x)\chi_S(x).
\]
The coefficients for which \(|S|=j\) constitute the \(j\)th
Fourier level. It will be convenient to work with the unnormalised
coefficients \(c_S(v)\), which are integers when \(v\) is Boolean.

\subsection{Chow parameters and threshold functions}\label{subsec:chow}

Let \(f\) be the Boolean function corresponding to \(A\). Then
\(c_\emptyset(f)=2|A|-N\). Also, since the sum of all the points of
the cube is zero, \(c_{\{i\}}(f)\) is twice the \(i\)th coordinate
of the vector sum of the points in \(A\). Thus the information we were
given about \(A\) amounts precisely to specifying the Fourier
coefficients of \(f\) of degrees 0 and 1. These \(n+1\) parameters
are generally known as the \emph{Chow parameters} of \(f\).

The separation property amounts to saying that \(f\) is a
\emph{linear threshold function}, that is, there are real numbers
\(w_1,\ldots,w_n\) and \(\theta\) such that
\[
 f(x)=\operatorname{sgn}\left(\sum_{i=1}^n w_ix_i-\theta\right)
\]
for all \(x\in\cube\), where \(\operatorname{sgn}\) denotes the sign
function. We may assume, without any loss, that the expression in
parentheses is non-zero for all \(x\).
Chow~\cite{Chow} proved that every linear threshold function is
uniquely determined by its Chow parameters. The same result was
proved independently by Tannenbaum (see O'Donnell and
Servedio~\cite{OS}). That is, if \(f\) is a linear threshold
function and \(g\) is any Boolean function having the same Chow
parameters as \(f\), then \(g=f\).

One might ask whether this property characterises the linear
threshold functions. Winder~\cite{Winder} showed that the class of
Boolean functions uniquely determined by their Chow parameters
properly contains the class of linear threshold functions.

A related problem, generally known as the \emph{Chow parameters
problem}, is that of finding weights and a threshold for a linear
threshold function, given its Chow parameters. There has also been
considerable interest in how accurately the parameters need to be
known in order to obtain a good approximation to the function
(see, for example,~\cite{Goldberg,Servedio,OS,DDFS}).

More generally, suppose that there is a polynomial \(p\) of degree
at most \(d\) such that \(f(x)p(x)>0\) for all \(x\in\cube\).
We say that \(p\) \emph{sign-represents} \(f\), or that \(f\) is
a polynomial threshold function (PTF) of degree at most \(d\).
A generalisation of Chow's theorem states that such a function is
uniquely determined among all Boolean functions by its Fourier
coefficients of degree at most \(d\) (see Bruck~\cite[Lemma~4.3]{Bruck}).
The \emph{generalised Chow parameters problem} is that of finding
a polynomial of degree at most \(d\) sign-representing a PTF of
degree at most \(d\), given its Fourier coefficients up to degree
\(d\). Diakonikolas and Kane~\cite{DK} showed that approximate
knowledge of these coefficients suffices for approximate
reconstruction of the function.
The least degree of a polynomial sign-representing \(f\) is known as
its \emph{threshold degree}. However, the Fourier coefficients up
to a degree smaller than the threshold degree may suffice to determine
\(f\). We will investigate how many Fourier levels are needed to
determine a typical Boolean function, and how this number compares
with its threshold degree.

\subsection{Fourier determination degree}\label{subsec:detdegree}

The Chow parameters constitute the first two Fourier levels of \(f\).
Suppose now that we are given some further Fourier coefficients.
Suppose, for example, that we are given, for each pair of distinct
coordinates \(i,j\), the coefficient \(c_{\{i,j\}}(f)\).
Writing \(A\) for the set of points at which \(f\) takes the value 1,
we have
\[
 c_{\{i,j\}}(f)=\sum_{x\in A}x_ix_j-\sum_{x\notin A}x_ix_j
 =2\sum_{x\in A}x_ix_j,
\]
where the last equality follows because the sum of \(x_ix_j\) over
the whole cube is zero.
More generally, suppose we are given the first \(d+1\) Fourier
levels of \(f\); that is, all its Fourier coefficients of degrees
0 to \(d\) inclusive. We will call
\[
 \Cvec(f)=(c_S(f):|S|\le d)
\]
the \emph{degree-\(d\) Chow vector} of \(f\). It has
\(m_{n,d}=\sum_{j=0}^d\binom nj\) entries.

For \(f\in\B\), let
\[
 [f]_d=\{g\in\B:\Cvec(g)=\Cvec(f)\}.
\]
Thus, \([f]_d\) is the equivalence class of \(f\) under the
equivalence relation on \(\B\) given by equality of degree-\(d\)
Chow vectors. Let
\[
 D_{\mathrm B}(f)=\min\{d:[f]_d=\{f\}\}.
\]
We call \(D_{\mathrm B}(f)\) the \emph{Fourier determination degree}
of \(f\). A member of \([f]_d\) other than \(f\) will be referred to
as a \emph{rival} of \(f\) at degree \(d\).
We will say that \(f\) is \emph{determined at degree \(d\)} if it has
no rival at that degree (that is, if \(D_{\mathrm B}(f)\le d\)).

Consider again the example in which \(A\) consists of two opposite
vertices. All \(2^{n-1}\) such pairs give the same Chow parameters,
namely \(c_\emptyset(f)=4-N\) and \(c_{\{i\}}(f)=0\) for
\(i=1,\ldots,n\). Conversely, these Chow parameters force the positive
set to consist of two points with vector sum zero, and hence to be a
pair of opposite vertices. Write \(A=\{u,-u\}\), where \(u_1=1\). Then, using
the expression above for the degree-2 coefficients, we have, for
\(j=2,\ldots,n\),
\[
 c_{\{1,j\}}(f)=2\sum_{x\in A}x_1x_j
 =2\bigl(u_1u_j+(-u_1)(-u_j)\bigr)=4u_j.
\]
These \(n-1\) additional coefficients determine the remaining
coordinates of \(u\), and hence specify the pair \(\{u,-u\}\)
completely. For \(n\ge2\), the Fourier determination degree of \(f\)
is therefore \(2\).

Denote the threshold degree of \(f\) by \(\td(f)\). By the
generalised Chow theorem, the Fourier coefficients of \(f\) of
degree at most \(\td(f)\) suffice to determine \(f\) uniquely among
Boolean functions. Hence
\[
 D_{\mathrm B}(f)\le\td(f).
\]
We will give a short proof of this inequality, since the argument
establishes a stronger result which will be useful subsequently.
Suppose that \(p\) is a polynomial of degree at most \(d\)
sign-representing \(f\), and that \(g\) is a function taking values
in \([-1,1]\) having the same Fourier coefficients as \(f\) up to
and including degree \(d\). Then
\[
 \widehat f(S)-\widehat g(S)
 =\frac1N\sum_x(f(x)-g(x))\chi_S(x)=0
\]
for every \(S\) with \(|S|\le d\). Since \(p\) is a linear combination
of these functions \(\chi_S\), it follows that
\[
 \sum_x(f(x)-g(x))p(x)=0.
\]
Now, if \(f(x)=1\), then \(p(x)>0\) and \(f(x)-g(x)\ge0\).
If \(f(x)=-1\), then \(p(x)<0\) and \(f(x)-g(x)\le0\). In either
case, \(p(x)(f(x)-g(x))\ge0\), with strict inequality whenever
\(f(x)\ne g(x)\). Since the sum of these terms is zero, we must have
\(f(x)=g(x)\) for all \(x\).
We have therefore proved that \(f\) is uniquely determined by its
Fourier coefficients of degree at most \(d\), even among functions
taking values in \([-1,1]\).

In fact, the least degree \(d\) for which the Fourier coefficients of
\(f\) up to degree \(d\) determine it among functions taking values
in \([-1,1]\) is precisely its threshold degree. To see this, suppose that
\(\td(f)>d\). By a consequence of Gordan's theorem (see
Sherstov~\cite[Theorem~2.2]{Sherstov}), there is a probability
distribution \(\mu\) on the cube such that
\[
 \sum_x\mu(x)f(x)p(x)=0
\]
for every polynomial \(p\) of degree at most \(d\). Taking
\(p=\chi_S\) for each \(S\) with \(|S|\le d\), we see that the
function \(\mu f\) has all its Fourier coefficients of degree at
most \(d\) equal to zero. Let \(g=(1-\mu)f\). Since \(\mu\) is a
probability distribution, \(0\le\mu(x)\le1\) for all \(x\), with
\(\mu(x)>0\) for at least one \(x\). Hence \(g\) takes values in
\([-1,1]\), and \(g\ne f\). Furthermore, since \(f-g=\mu f\), the Fourier
coefficients of \(f\) and \(g\) agree up to degree \(d\). This
proves the assertion.

\subsection{Random Boolean functions and previous results}

Choose \(f\) uniformly at random from \(\B\). Equivalently, for
each of the \(N\) points \(x\) of the cube, choose \(f(x)\) to be
\(1\) or \(-1\), each with probability \(1/2\), these choices
being made independently. We denote the random variable
\(D_{\mathrm B}(f)\) by \(D_n\).

Vershynin~\cite[Theorem~1.3, its proof, and Question~1.4]{Vershynin}
showed that if \(0<c<1/2\) is fixed then, for almost every Boolean
function \(f\), there is a function taking values in the open
interval \((-1,1)\) having the same Fourier coefficients as \(f\)
up to and including degree \(\lfloor cn\rfloor\). Such a function
differs from \(f\) at every point of the cube. To show that \(f\) is
not uniquely determined among Boolean functions, we need to find
a Boolean function \(g\ne f\) having the same Fourier coefficients
up to this degree. We do not require \(g\) to differ from \(f\) at
every point of the cube, but we do require \(g\) itself to be Boolean.
Vershynin asked whether one could find such a Boolean function and
whether \(n/2\) is the correct threshold for determination.

Chen~\cite[Theorems~2--4]{Chen} showed that such a Boolean function
exists for almost every \(f\), for any fixed \(0<c<1/2\).
Chen's bounds imply that the determination degree is asymptotic to
\(n/2\) in probability, but do not establish whether it is typically
less than or greater than \(n/2\).
In our notation, it follows from Chen's results that, for each fixed
\(\lambda>1/\sqrt2\), with probability tending to one as \(n\)
tends to infinity,
\[
 \frac n2-\lambda\sqrt{n\ln n}<D_n\le\frac n2+\lambda\sqrt{n\ln n}.
\]
To obtain the lower bound, Chen upper bounds the number of possible
distinct Chow vectors. The upper bound is obtained in quite a
different way. One natural thing to do, given the Fourier coefficients
of \(f\) up to degree \(d\), is to take the sign of the Fourier
expansion truncated at degree \(d\). Chen shows that if
\(d\ge n/2+\lambda\sqrt{n\ln n}\) then, for all sufficiently
large \(n\), with probability at least \(1-2^{-n}\),
\[
 f(x)=\operatorname{sgn}\left(\sum_{|S|\le d}\widehat f(S)\chi_S(x)\right)
 \quad\text{for every }x\in\cube.
\]
Thus, for these values of \(d\), the generalised Chow parameters
problem has a simple solution for almost every Boolean function.
We can use the Fourier coefficients up to degree \(d\) themselves
as the weights in a polynomial threshold representation.

The upper bound on the determination degree can also be deduced
from an earlier result of O'Donnell and
Servedio~\cite[Theorem~8 and its proof]{OSext}. Applying their result
to the set of all monomials \(\chi_S\) of degree at most \(d\), and
using a standard estimate of a binomial tail probability, we obtain,
under the same condition on \(d\) and with probability at least
\(1-2^{-n}\), a polynomial \(p\) which is a positive scalar multiple
of the truncated Fourier expansion and satisfies
\(|p(x)-f(x)|<1\) for all \(x\in\cube\). Hence the truncated Fourier
expansion itself sign-represents \(f\). Since \(f\) is sign-represented
by a polynomial of degree at most \(d\), the result proved in
Section~\ref{subsec:detdegree} tells us that the degree-\(d\) Chow
vector determines \(f\) even among functions taking values in
\([-1,1]\).

We will show that, for almost every Boolean function, we can stop
short of \(n/2\) and determine, asymptotically, by how much.

\subsection{Main results}

\begin{mainthm}\label{thm:A}
Let \(f\) be chosen uniformly at random from the Boolean functions
of \(n\) variables. Then, as \(n\to\infty\),
\[
 \frac{n/2-D_{\mathrm B}(f)}{\sqrt{n\ln n}}\longrightarrow\frac12
              \qquad\text{in probability}.
\]
\end{mainthm}

The proof of Theorem~\ref{thm:A} shows, moreover, that a prescribed
collection of \(O(N\sqrt{(\ln n)/n})\) Fourier coefficients, namely all
those of degree at most a suitably chosen \(d\), suffices to distinguish
almost every Boolean function from all other Boolean functions. Thus, a vanishing proportion of the
Fourier coefficients, with their indices specified in advance,
suffices for determination.

Almost every Boolean function of \(n\) variables has threshold
degree at least \(\lfloor n/2\rfloor\)~\cite[Theorem~4]{Anthony95}
and at most \(\lceil n/2\rceil\)~\cite[Theorem~1]{AnthonyCentral}.
By the generalised Chow theorem, the latter bound improves Chen's
upper bound on the Fourier determination degree to \(\lceil n/2\rceil\)
for almost every Boolean function. To obtain the following corollary,
we combine Theorem~\ref{thm:A} with the 1995 result~\cite{Anthony95}
for the lower bound on \(\td(f)-D_{\mathrm B}(f)\), and with the
centrality result of the preprint~\cite{AnthonyCentral} for the
upper bound.

\begin{corollary}\label{cor:gap}
For \(f\) chosen uniformly from \(\B\),
\[
 \frac{\td(f)-D_{\mathrm B}(f)}{\sqrt{n\ln n}}
 \longrightarrow\tfrac12\qquad\text{in probability}.
\]
\end{corollary}

The converse of the generalised Chow theorem would assert that if
a Boolean function \(f\) is uniquely determined among Boolean
functions by its degree-\(d\) Chow vector, then it is a PTF of degree
at most \(d\). As we have seen, Winder showed that this is false
for \(d=1\). For a given \(f\), the converse fails precisely when
\(D_{\mathrm B}(f)\le d<\td(f)\). Theorem~\ref{thm:A}
and the 1995 lower bound~\cite{Anthony95} alone show that, for
almost every Boolean function \(f\), the converse fails throughout
the range \(D_{\mathrm B}(f)\le d<\lfloor n/2\rfloor\), which
contains \((\tfrac12+o(1))\sqrt{n\ln n}\) integers. At each of these
degrees, Chen's reconstruction procedure using the truncated Fourier
expansion must fail. The centrality result~\cite{AnthonyCentral}
shows that, for almost every \(f\), the converse can fail for at
most one further degree.

By the result established in Section~\ref{subsec:detdegree}, the
degree required for determination among functions taking values in
\([-1,1]\) is exactly the threshold degree. Thus the corresponding
determination problems for the two classes of functions have
substantially different answers.

In proving Theorem~\ref{thm:A}, we obtain rather more precise
information about the location of \(D_n\). We determine explicitly
two integers \(\ell_n\) and \(u_n\) such that
\[
 \Pr(\ell_n\le D_n\le u_n)\longrightarrow1
\]
and
\[
 u_n-\ell_n\sim\frac12\sqrt{\frac n{\ln n}}\,\ln\ln n.
\]
In particular, for all sufficiently large \(n\), the median of
\(D_n\) lies in this interval. Although the width of the interval
tends to infinity, we will show that the distribution of \(D_n\)
is concentrated about its median, uniformly in \(n\).
Let \(q_n\) denote the lower median of \(D_n\), that is,
\[
 q_n=\min\{d:\Pr(D_n\le d)\ge1/2\}.
\]

\begin{mainthm}\label{thm:B}
For every \(n\ge1\) and every integer \(d\ge0\),
\[
                \Pr(D_n>d+1)\le\Pr(D_n>d)^2.
\]
Furthermore, the lower medians satisfy
\[
 q_{n+1}-q_n\in\{0,1\},
\]
and, for every integer \(r\ge0\),
\[
 \Pr(D_n>q_n+r)\le2^{-2^r},\qquad
 \Pr(D_n<q_n-r)\le2^{-2^r}.
\]
\end{mainthm}

The first inequality shows that the proportion of Boolean functions
which remain undetermined at degree \(d+1\) is at most the square
of the corresponding proportion at degree \(d\). The two tail bounds
show that the proportion
of functions whose determination degree differs from the median by
more than \(r\) is at most \(2^{1-2^r}\), independently of \(n\).

In Section~\ref{sec:lower}, we obtain a lower bound on the
determination degree by a weighted count of the possible degree-\(d\)
Chow vectors. In fact, Proposition~\ref{prop:many} shows that almost
every Boolean function has doubly exponentially many rivals (in \(n\))
at every degree below the explicit lower bound \(\ell_n\) that we
obtain there. In Section~\ref{sec:upper}, we obtain an upper bound
by estimating the expected number of rivals of a randomly chosen
Boolean function. Here we draw on the work of Plasma AI~\cite{Plasma}
on a colouring problem for the cube. The argument uses the reverse
Minkowski theorem of Regev and Stephens-Davidowitz~\cite{RSD}
and a determinant inequality proved by Plasma AI.
In Appendix~\ref{app:det}, we give an alternative, self-contained proof
of the latter, based on restrictions to opposite faces of the cube,
and explain why the same quantity \(A_{n,d}\), defined in~\eqref{eq:A},
arises in both of our counting arguments: it is the base-2 logarithm
of the determinant of the lattice of integer-valued functions of
Fourier degree at most \(d\).
In Section~\ref{sec:median}, we prove Theorem~\ref{thm:B} by
relating the Fourier coefficients of a Boolean function to those
of its restrictions to two opposite faces.
We also pose a question concerning the location of the distribution
of \(D_n\).

\section{Counting the possible Chow vectors}\label{sec:lower}

We will obtain our lower bound on the Fourier determination degree
by refining the counting argument used by Chen~\cite[Theorem~3]{Chen}.
Suppose that there are \(K\) distinct degree-\(d\) Chow vectors.
Since a Boolean function has no rival at degree \(d\) precisely when
its Chow vector occurs only once, at most \(K\) of the \(2^N\) Boolean
functions can have no rival at degree \(d\). Consequently, if
\(K=o(2^N)\), almost every Boolean function has a rival at degree \(d\).

\paragraph{The heuristic count.}
Each \(c_S(f)\) is the sum of \(N\) terms, each of which is 1 or
\(-1\), so has \(N+1\) possible values. Allowing all these
possibilities for each coefficient, as in Chen's count, gives
at most \((N+1)^{m_{n,d}}\) Chow vectors. Now, for a randomly
chosen Boolean function \(f\), the values \(f(x)\) are independent,
each equally likely to be 1 or \(-1\). For any fixed \(S\), the
same is true of the products \(f(x)\chi_S(x)\), since each
\(\chi_S(x)\) is a fixed sign. Thus \(c_S(f)\) is the sum of \(N\)
independent random variables, each of mean zero and variance 1,
and so has mean zero and standard deviation \(\sqrt N\).
By Chebyshev's inequality, for any \(C>0\),
\[
 \Pr\bigl(|c_S(f)|>C\sqrt N\bigr)\le\frac{1}{C^2}.
\]
Thus, by choosing \(C\) sufficiently large, independently of \(n\),
we can ensure that \(c_S(f)\) lies in the interval
\([-C\sqrt N,C\sqrt N]\) with probability as close to 1 as we please.
Since the possible values of \(c_S(f)\) are spaced 2 apart,
this interval contains only \(O(\sqrt N)\) such values. This
suggests that we might hope to replace the factor \(N+1\) in
Chen's count by a factor of order \(\sqrt N\).

A further saving can be made by taking account of the restrictions
that knowledge of the Fourier coefficients of lower degree imposes
on the possible values of those of higher degree. Suppose, for
instance, that we know \(c_\emptyset(f)\). Then we know the number
of points in \(A=\{x:f(x)=1\}\), since \(c_\emptyset(f)=2|A|-N\).
Now, as we observed in Section~\ref{subsec:chow},
\[
 c_{\{i\}}(f)=2\sum_{x\in A}x_i,
\]
since the sum of the \(i\)th coordinates over the whole cube is
zero. Each summand is either 1 or \(-1\), so the sum has the same
parity as \(|A|\). We therefore know \(c_{\{i\}}(f)\) modulo 4.
The admissible integers for each coefficient of degree 1 are
consequently spaced 4 apart, approximately halving the number of
possibilities we need to consider.

More generally, let \(|S|=j\) and suppose we have specified all
the coefficients of degree less than \(j\). The product
\(\prod_{i\in S}(1+x_i)\) is zero unless all the coordinates
indexed by \(S\) are 1, in which case it is \(2^j\). Hence
\[
 \sum_{x\in\cube}f(x)\prod_{i\in S}(1+x_i)
 =2^j\sum_{x:\,x_i=1\ (i\in S)}f(x).
\]
The sum on the right consists of \(2^{n-j}\) terms, each of which
is either \(1\) or \(-1\). Since both \(1\) and \(-1\) are congruent
to \(1\) modulo 2, the sum is congruent, modulo 2, to the number
of summands, \(2^{n-j}\). Multiplying by \(2^j\), we see that the
right-hand side is congruent to \(2^j2^{n-j}=N\) modulo \(2^{j+1}\).
Expanding the product on the left gives
\[
 \sum_{x\in\cube}f(x)\prod_{i\in S}(1+x_i)
 =\sum_{T\subseteq S}\sum_{x\in\cube}f(x)\chi_T(x)
 =\sum_{T\subseteq S}c_T(f).
\]
It follows that
\begin{equation}\label{eq:cong}
 \sum_{T\subseteq S}c_T(f)\equiv N\pmod{2^{j+1}}.
\end{equation}
Since we have already specified the coefficients of degree less than
\(j\), the only unknown term on the left is \(c_S(f)\). Thus we know
its residue modulo \(2^{j+1}\). Its possible values therefore
belong to an arithmetic progression with common difference
\(2^{j+1}\), whereas without this information we know only that
\(c_S(f)\) is an even integer. (For related uses of these congruences,
see~\cite[(12), p.~93]{Denisov00} and the research note \emph{The
Boolean moment route} by Plasma AI on Erd\H{o}s
Problem~774~\cite{Plasma}.)

We can now combine the two savings. To see the effect of doing so,
consider an interval of length \(2\sqrt N\). Once the coefficients of
lower degree have been specified, the admissible values of a
coefficient of degree \(j\) belong to an arithmetic progression with
common difference \(2^{j+1}\). The number of integers in that
progression lying in the interval differs by at most 1 from
\[
 \frac{2\sqrt N}{2^{j+1}}=2^{n/2-j}.
\]
Taking \(2^{n/2-j}\) as our estimate for the number
of possible values of each of the \(\binom nj\) coefficients of
degree \(j\), and multiplying over \(j=0,1,\ldots,d\), gives
\[
 \prod_{j=0}^d\bigl(2^{n/2-j}\bigr)^{\binom nj}=2^{A_{n,d}},
\]
where the quantity \(A_{n,d}\) is given by
\begin{equation}\label{eq:A}
 A_{n,d}=\sum_{j=0}^d(n/2-j)\binom nj=\frac n2\binom{n-1}{d}.
\end{equation}
The second equality follows on summing the identities
\[
 (n/2-j)\binom nj
 =\frac n2\left(\binom{n-1}{j}-\binom{n-1}{j-1}\right).
\]
The quantity \(A_{n,d}\) will also arise in the argument of
Section~\ref{sec:upper}. This gives \(2^{A_{n,d}}\) as a heuristic
estimate for the number of Chow vectors we need to consider.
The difficulty is that we cannot expect all the coefficients
to lie in such an interval. We will make the argument rigorous by
bounding the sum of their absolute values and using a weighted
count of the possible Chow vectors.

\paragraph{Estimating \(A_{n,d}\).}
For degrees \(d\) such that \(n/2-d\to\infty\), our heuristic count
suggests, by the observation at the beginning of this section, that
almost every Boolean function has a rival at degree \(d\) if
\(2^{A_{n,d}}=o(2^N)\). We would therefore like to
know for what values of \(d\) the quantity \(A_{n,d}\) is
appreciably less than \(N\). Since the binomial coefficient
in~\eqref{eq:A} has centre \((n-1)/2\), put \(t=(n-1)/2-d\).
We will show that, uniformly for \(|t|=O(\sqrt{n\ln n})\),
\begin{equation}\label{eq:local}
 \ln\frac{A_{n,d}}N=\frac12\ln\frac n{8\pi}-\frac{2t^2}{n}
             +O\left(\frac{(\ln n)^2}{n}\right).
\end{equation}
At \(d_0=\lfloor(n-1)/2\rfloor\), Stirling's formula gives
\[
 \frac{A_{n,d_0}}{N}
 =\frac{n}{2^{n+1}}\binom{n-1}{d_0}
 =\sqrt{\frac n{8\pi}}\bigl(1+O(1/n)\bigr).
\]
Thus~\eqref{eq:local} holds when \(d=d_0\), since \(t\) is then
either 0 or \(1/2\). To establish~\eqref{eq:local} at other values
of \(d\), let
\[
 E_{n,d}=\ln\frac{A_{n,d}}N-\frac12\ln\frac n{8\pi}
          +\frac{2t^2}{n}.
\]
We will estimate the difference between the errors at successive
degrees. Recall that \(t=(n-1)/2-d\). The values of this quantity
at degrees \(d\) and \(d-1\) are \(t\) and \(t+1\), respectively.
Hence, by~\eqref{eq:A},
\[
 \begin{aligned}
 E_{n,d}-E_{n,d-1}
 &=\ln\frac{A_{n,d}}{A_{n,d-1}}
   +\frac{2t^2}{n}-\frac{2(t+1)^2}{n}\\
 &=\ln\frac{n-d}{d}-\frac{2(2t+1)}{n}.
 \end{aligned}
\]
Writing \(z=(2t+1)/n\), we obtain, by the Taylor expansion of
the logarithm,
\[
 E_{n,d}-E_{n,d-1}
 =\ln\frac{1+z}{1-z}-2z=O(|z|^3).
\]
For \(d<d_0\), summing the successive differences gives
\[
 |E_{n,d}|\le |E_{n,d_0}|
  +\sum_{r=d+1}^{d_0}|E_{n,r}-E_{n,r-1}|,
\]
and the case \(d>d_0\) is analogous. There are
\(O(\sqrt{n\ln n})\) steps between \(d_0\) and \(d\), and at each
step \(|z|=O(\sqrt{\ln n/n})\). Since \(E_{n,d_0}=O(1/n)\), it
follows that
\[
 \begin{aligned}
 E_{n,d}
 &=O\left(\frac1n\right)
  +O\left(\sqrt{n\ln n}\left(\frac{\ln n}{n}\right)^{3/2}\right)\\
 &=O\left(\frac{(\ln n)^2}{n}\right),
 \end{aligned}
\]
establishing~\eqref{eq:local}.

We will use~\eqref{eq:local} to find an explicit integer \(\ell_n\)
such that almost every Boolean function has a rival at degree
\(\ell_n-1\). This will establish the lower bound in Theorem~\ref{thm:A}
and will also be useful when we discuss the location of the median
in Section~\ref{sec:median}. To identify a degree at which \(A_{n,d}\)
is approximately \(N\), we consider the positive value of \(t\) for
which the two leading terms in~\eqref{eq:local} cancel. For
sufficiently large \(n\), solving the equation
\[
 \frac{2t^2}{n}=\frac12\ln\frac n{8\pi}
\]
for positive \(t\), we obtain
\[
 t=\frac12\sqrt{n\ln\frac n{8\pi}}.
\]
We denote this value of \(t\) by \(s\). Since \(t=(n-1)/2-d\), the
corresponding degree would be \((n-1)/2-s\). We therefore define
\[
 \ell_n=\left\lfloor\frac n2-s\right\rfloor,
\]
which differs from \((n-1)/2-s\) by at most \(1/2\). Thus, at degree
\(d=\ell_n\), we have \(s-1/2\le t\le s+1/2\). Hence, at
\(d=\ell_n-1\), \(t=(n-1)/2-\ell_n+1\ge s+1/2\), and at
\(d=\ell_n+1\), \(t=(n-1)/2-\ell_n-1\le s-1/2\). We will use
these inequalities to estimate \(A_{n,d}-N\) at the two degrees.

By the definition of \(s\), equation~\eqref{eq:local} can be written as
\[
 \ln\frac{A_{n,d}}N=\frac{2s^2}{n}-\frac{2t^2}{n}
                  +O\left(\frac{(\ln n)^2}{n}\right).
\]
At degree \(\ell_n-1\), we therefore have
\[
 \begin{aligned}
 \ln\frac{A_{n,\ell_n-1}}N
 &\le\frac{2s^2}{n}-\frac{2(s+1/2)^2}{n}
                  +O\left(\frac{(\ln n)^2}{n}\right)\\
 &=-\frac{2s}{n}+O\left(\frac{(\ln n)^2}{n}\right).
 \end{aligned}
\]
Similarly, at degree \(\ell_n+1\), since \(0<t\le s-1/2\) for
sufficiently large \(n\),
\[
 \begin{aligned}
 \ln\frac{A_{n,\ell_n+1}}N
 &\ge\frac{2s^2}{n}-\frac{2(s-1/2)^2}{n}
                  +O\left(\frac{(\ln n)^2}{n}\right)\\
 &=\frac{2s}{n}+O\left(\frac{(\ln n)^2}{n}\right).
 \end{aligned}
\]
Since \(2s/n\sim\sqrt{\ln n/n}\), and the error terms are of
smaller order, putting
\[
 R=N\sqrt{\frac{\ln n}{n}},
\]
we obtain
\[
 \ln\frac{A_{n,\ell_n-1}}N\le-(1-o(1))\frac RN,\qquad
 \ln\frac{A_{n,\ell_n+1}}N\ge(1-o(1))\frac RN.
\]
Exponentiating, and using \(R/N\to0\), gives
\begin{equation}\label{eq:round}
 A_{n,\ell_n-1}\le N-(1-o(1))R,\qquad
 A_{n,\ell_n+1}\ge N+(1-o(1))R.
\end{equation}
We will use the first of these inequalities in proving the following
proposition. The second will be used in our discussion of the
location of the median in Section~\ref{sec:median}.

\paragraph{The number of functions with a given Chow vector.}
We now make the counting argument precise.

\begin{proposition}\label{prop:many}
For each fixed \(0<\gamma<1\),
\[
 \Pr\bigl(|[f]_r|\ge2^{\gamma R}\text{ for all }0\le r<\ell_n\bigr)
       \ge1-2^{-(1-\gamma-o(1))R}.
\]
\end{proposition}

\begin{proof}
Since \([f]_d\subseteq[f]_r\) for \(0\le r\le d\), it suffices to
take \(d=\ell_n-1\). Fix \(0<\gamma<1\). Our aim is to bound
the number of Boolean functions \(f\) for which
\(|[f]_d|<2^{\gamma R}\).

\medskip\noindent
\emph{Reduction to a counting problem.}
Suppose that we set aside a proportion at most \(\varepsilon\) of
the Boolean functions for the purposes of counting Chow vectors,
and that
there are \(K\) distinct degree-\(d\) Chow vectors among the
remaining functions. Of these \(K\) Chow vectors, consider those
corresponding to equivalence classes with fewer than
\(2^{\gamma R}\) members. There are at most \(K\) such classes,
each containing fewer than \(2^{\gamma R}\) functions. Hence
at most \(K2^{\gamma R}\) of the remaining functions belong to
such classes. Allowing also for the functions we set aside, we obtain
\[
 \Pr\bigl(|[f]_d|<2^{\gamma R}\bigr)
 \le\frac{K2^{\gamma R}}{2^N}+\varepsilon.
\]
Put \(m=m_{n,d}\). We will set aside those Boolean functions for which
\[
 \sum_{|S|\le d}|c_S(f)|>2\sqrt{NRm}.
\]
We will first bound the proportion \(\varepsilon\) of Boolean functions
satisfying this inequality and then bound the number \(K\) of distinct
Chow vectors of the remaining functions.

\medskip\noindent
\emph{Bounding the proportion of functions set aside.}
Before establishing these bounds, we first show that \(m=o(R)\).
Let \(A=A_{n,d}\). Since
\[
 A=\sum_{j=0}^d\left(\frac n2-j\right)\binom nj
 \ge\left(\frac n2-d\right)m,
\]
and since, by~\eqref{eq:round}, \(A\le N\) at degree \(d=\ell_n-1\),
we have
\[
 m\le\frac{A}{n/2-d}\le\frac Ns,
\]
where the last inequality follows from the definition of \(\ell_n\).
Now, by the definitions of \(s\) and \(R\),
\[
 \frac Ns\sim\frac{2N}{\sqrt{n\ln n}}=\frac{2R}{\ln n}.
\]
Hence \(m=O(R/\ln n)=o(R)\).

To bound the sum of the absolute values of the Fourier coefficients,
we will express it as the maximum of sums to which Hoeffding's
inequality can be applied. Now
\[
 \sum_{|S|\le d}|c_S(f)|
 =\max_{\sigma\in\{-1,1\}^{m}}\sum_{|S|\le d}\sigma_Sc_S(f).
\]
For any fixed choice of signs \(\sigma\), using the definition of
\(c_S(f)\) and interchanging the order of summation gives
\[
 \sum_{|S|\le d}\sigma_Sc_S(f)=\sum_x f(x)v_\sigma(x),
\]
where
\[
 v_\sigma(x)=\sum_{|S|\le d}\sigma_S\chi_S(x).
\]
For fixed \(\sigma\), the values \(v_\sigma(x)\) are constants, and
hence the summands \(f(x)v_\sigma(x)\) are independent random variables.
We can therefore apply Hoeffding's inequality to each of the \(2^m\)
signed sums. By orthogonality,
\[
 \sum_x v_\sigma(x)^2=N\sum_{|S|\le d}\sigma_S^2=Nm.
\]
The independent random variables \(f(x)v_\sigma(x)\) have mean zero
and take values in the intervals
\([-|v_\sigma(x)|,|v_\sigma(x)|]\), respectively. Hence, by
Hoeffding's inequality, for \(T>0\),
\[
 \begin{aligned}
 \Pr\left(\sum_x f(x)v_\sigma(x)>T\right)
 &\le\exp\left(-\frac{2T^2}{4\sum_xv_\sigma(x)^2}\right)\\
 &=\exp\left(-\frac{T^2}{2Nm}\right).
 \end{aligned}
\]
Taking \(T=2\sqrt{NRm}\), we obtain
\[
 \Pr\left(\sum_x f(x)v_\sigma(x)>2\sqrt{NRm}\right)\le e^{-2R}.
\]
Recalling that the sum of the absolute values is the maximum of these
signed sums, we obtain, by the union bound over all \(2^m\) choices of signs,
\[
 \Pr\left(\sum_{|S|\le d}|c_S(f)|>2\sqrt{NRm}\right)
 \le 2^me^{-2R}.
\]
Thus, since \(m=o(R)\),
\[
 \varepsilon\le 2^me^{-2R}=e^{-(2-o(1))R}.
\]

\medskip\noindent
\emph{Assigning weights to the Chow vectors.}
We will now bound \(K\), the number of distinct Chow vectors satisfying
\[
 \sum_{|S|\le d}|c_S|\le 2\sqrt{NRm}.
\]
To make use of this bound, we give each Chow vector
\(\mathbf c=(c_S:|S|\le d)\) the weight
\[
 \omega(\mathbf c)=\exp\left(-\frac1{\sqrt N}\sum_{|S|\le d}|c_S|\right).
\]
Each of the \(K\) vectors we wish to count has weight at least
\(e^{-2\sqrt{Rm}}\). Since all weights are positive, we have
\[
 K e^{-2\sqrt{Rm}}\le\sum_{\mathbf c}\omega(\mathbf c),
\]
where the sum on the right is over all distinct degree-\(d\) Chow
vectors of Boolean functions, including those of the functions we
previously set aside. Thus an upper bound on this sum will give us
an upper bound on \(K\). The advantage of our choice of weight is that
it can be written as a product
\[
 \omega(\mathbf c)=\prod_{|S|\le d}e^{-|c_S|/\sqrt N}.
\]

Order the sets \(S_1,\ldots,S_m\) by increasing cardinality, breaking
ties arbitrarily. For \(0\le i\le m\), let
\[
 \mathcal V_i=\{(c_{S_1}(f),\ldots,c_{S_i}(f)): f\in\B\}.
\]
Thus \(\mathcal V_i\) is the set of vectors obtained by retaining
only the first \(i\) entries of every degree-\(d\) Chow vector.
Define
\[
 W_i=\sum_{(a_1,\ldots,a_i)\in\mathcal V_i}\prod_{k=1}^i e^{-|a_k|/\sqrt N}.
\]
In particular, \(W_0=1\), and \(W_m\) is the total weight of all
distinct degree-\(d\) Chow vectors.

\medskip\noindent
\emph{Bounding the total weight.}
Fix a vector \((a_1,\ldots,a_{i-1})\in\mathcal V_{i-1}\).
We consider all members of \(\mathcal V_i\) of the form
\((a_1,\ldots,a_{i-1},a)\), that is, those whose first \(i-1\) entries
are unchanged. Their total weight is
\[
 \left(\prod_{k=1}^{i-1}e^{-|a_k|/\sqrt N}\right)
 \sum_{\substack{a:\,(a_1,\ldots,a_{i-1},a)\in\mathcal V_i}}
 e^{-|a|/\sqrt N}.
\]
The factors corresponding to the first \(i-1\) entries can be taken
outside the sum because these entries are fixed. Let \(j=|S_i|\) and
put \(Q_j=2^{j+1}\). Since the ordering ensures that all coefficients
of degree less than \(j\) occur among the first \(i-1\) coefficients,
congruence~\eqref{eq:cong} determines the residue \(\rho\) of \(a\)
modulo \(Q_j\). We can therefore obtain an upper bound on the sum
by allowing all integers in this residue class, whether or not
they occur as the \(i\)th coefficient of a Chow vector extending the
fixed vector. We thus seek an upper bound on
\[
 \sum_{\substack{a\in\mathbb Z\\a\equiv\rho\pmod{Q_j}}}e^{-|a|/\sqrt N}
\]
that holds for every residue class \(\rho\).

The non-negative integers in the residue class are of the form
\(a_0+kQ_j\), for \(k=0,1,\ldots\), where \(a_0\) is the smallest
non-negative integer in the class. Their weights form a geometric
series with first term at most 1 and common ratio \(e^{-Q_j/\sqrt N}\).
The weights of the negative integers in the residue class form
another such series, since their absolute values are also spaced
\(Q_j\) apart. Hence
\[
 \sum_{\substack{a\in\mathbb Z\\a\equiv\rho\pmod{Q_j}}}e^{-|a|/\sqrt N}
 \le\frac{2}{1-e^{-Q_j/\sqrt N}}.
\]
Since \(e^u-1\ge u\) for \(u>0\), we have
\[
 \frac{2}{1-e^{-u}}=2+\frac{2}{e^u-1}\le2+\frac{2}{u}.
\]
Taking \(u=Q_j/\sqrt N\), and recalling that \(j\le d<n/2\), we obtain
\[
 \begin{aligned}
 \sum_{a\equiv\rho\pmod{Q_j}} e^{-|a|/\sqrt N}
 &\le 2+\frac{2\sqrt N}{Q_j}\\
 &=2+2^{n/2-j}\\
 &\le 3\cdot 2^{n/2-j}.
 \end{aligned}
\]
Thus the total weight of all extensions of the fixed vector
\((a_1,\ldots,a_{i-1})\) is at most
\[
 3\cdot 2^{n/2-|S_i|}\prod_{k=1}^{i-1}e^{-|a_k|/\sqrt N}.
\]
Every member of \(\mathcal V_i\) is an extension of exactly one member
of \(\mathcal V_{i-1}\). Summing over all members of \(\mathcal V_{i-1}\),
and using the fact that our bound holds for every residue class,
we obtain
\[
 W_i\le 3\cdot 2^{n/2-|S_i|}W_{i-1}.
\]
Since \(W_0=1\), successive applications of this inequality give
\[
 \begin{aligned}
 W_m&\le\prod_{i=1}^m\bigl(3\cdot 2^{n/2-|S_i|}\bigr)\\
    &=3^m2^{\sum_{i=1}^m(n/2-|S_i|)}\\
    &=3^m2^A.
 \end{aligned}
\]

\medskip\noindent
\emph{Completion of the proof.}
Recalling that \(Ke^{-2\sqrt{Rm}}\le W_m\), we therefore have
\[
 K\le 3^m2^Ae^{2\sqrt{Rm}}.
\]
Taking logarithms to base 2 gives
\[
 \log_2 K\le A+m\log_2 3+\frac{2\sqrt{Rm}}{\ln2}.
\]
Since \(m=o(R)\), we also have \(\sqrt{Rm}=o(R)\), and hence,
by~\eqref{eq:round},
\[
 \log_2 K\le A+o(R)\le N-(1-o(1))R.
\]

Returning to the probability bound established at the beginning of
the proof, we obtain
\[
 \begin{aligned}
 \Pr\bigl(|[f]_d|<2^{\gamma R}\bigr)
 &\le\frac{K2^{\gamma R}}{2^N}+\varepsilon\\
 &\le 2^{-(1-\gamma-o(1))R}+e^{-(2-o(1))R}\\
 &\le 2^{-(1-\gamma-o(1))R},
 \end{aligned}
\]
where the final inequality follows by writing the second term as
\(2^{-(2/\ln2-o(1))R}\). Since \(2/\ln2>1-\gamma\), this is
smaller than the first term for sufficiently large \(n\), and a
factor of 2 can be absorbed into the \(o(1)\) term in the exponent,
since \(R\to\infty\).
This completes the proof.
\end{proof}

Proposition~\ref{prop:many} shows that almost every Boolean function
has at least \(2^{\gamma R}-1\) rivals at every degree below
\(\ell_n\), for any fixed \(0<\gamma<1\), where
\(R=2^n\sqrt{\ln n/n}\). Moreover, the proportion of functions
for which this fails is exponentially small in \(R\).
In particular, \(\Pr(D_n\ge\ell_n)\to1\).
Since \(\ell_n=n/2-(\tfrac12+o(1))\sqrt{n\ln n}\), this
establishes the lower bound for the Fourier determination degree
in Theorem~\ref{thm:A}.

\section{Counting the rivals}\label{sec:upper}

In Section~\ref{sec:lower}, we obtained an upper bound on the number of distinct
degree-\(d\) Chow vectors arising from almost all Boolean functions,
and thereby showed that almost every Boolean function has rivals
when \(d<\ell_n\). To establish an upper bound on the determination
degree, we could seek a lower bound on the total number of distinct
Chow vectors. To see this, suppose that there are \(K\) distinct
degree-\(d\) Chow vectors and that \(K_1\) of the corresponding
equivalence classes contain precisely one function. Since each of
the remaining \(K-K_1\) classes contains at least 2 functions, we have
\[
 2^N\geq K_1+2(K-K_1)=2K-K_1,
\]
and hence \(K_1\geq 2K-2^N\). Thus, if we could show that
\(K\sim 2^N\), it would follow that almost every Boolean function
is uniquely determined by its degree-\(d\) Chow vector. However,
the counting method of Section~\ref{sec:lower} does not provide a lower bound
on \(K\). We will instead estimate the expected number of rivals
of a randomly chosen Boolean function. If this expectation tends
to zero, then so does the probability that the function has even
one rival at degree \(d\). We will obtain an expression for the
expectation by considering the ways in which a function can be
changed without altering its degree-\(d\) Chow vector.

\paragraph{The expected number of rivals.}
We will describe possible changes to a Boolean function by means of a
function \(\phi\) taking values in \(\{-1,0,1\}\), which we will call
a change function. At each point \(x\) of the cube, the value
\(\phi(x)\) specifies a change from 1 to \(-1\) if \(\phi(x)=1\),
a change from \(-1\) to 1 if \(\phi(x)=-1\), and no change if
\(\phi(x)=0\). We require that \(\phi\) is not identically zero,
since we wish to change the value of the Boolean function at one or
more points. A change function can be applied to a Boolean
function \(f\) only if every prescribed change can be made in the
specified direction. We say that \(\phi\) is compatible with \(f\)
if this is the case; that is, if \(f(x)=\phi(x)\) whenever
\(\phi(x)\ne0\). At points where \(\phi(x)=0\), there is no
restriction on \(f(x)\). Applying a compatible change function
to \(f\) produces the Boolean function
\[
 g=f-2\phi,
\]
which differs from \(f\).

Since the Fourier coefficients \(c_S(v)\) are defined for any
real-valued function \(v\) on the cube, we extend our earlier
notation and write
\[
 \Cvec(v)=(c_S(v):|S|\le d).
\]
Suppose that \(\phi\) is a change function compatible with \(f\),
and let \(g=f-2\phi\). By linearity of the Fourier coefficients,
we have
\[
 \Cvec(g)=\Cvec(f)-2\Cvec(\phi).
\]
Thus applying a compatible change function \(\phi\) produces a
rival of \(f\) at degree \(d\) if and only if \(\Cvec(\phi)=0\).
Let \(\mathcal T_d\) denote the set of all change functions
satisfying this condition. The important point is that
\(\mathcal T_d\) depends only on \(n\) and \(d\), and can be defined
before choosing \(f\).

For each \(\phi\in\mathcal T_d\), let \(w(\phi)=|\supp\phi|\),
the number of points at which \(\phi\) is non-zero and therefore
prescribes a change. The probability that \(\phi\) is compatible
with a randomly chosen Boolean function \(f\) is
\[
 2^{-w(\phi)},
\]
since compatibility requires \(f\) to take prescribed values at
\(w(\phi)\) distinct points, and the values of \(f\) at these points
are chosen independently, each being 1 or \(-1\) with probability
\(1/2\). Each change function \(\phi\in\mathcal T_d\) compatible
with \(f\) gives a rival \(f-2\phi\) of \(f\). Conversely, every
rival \(g\) of \(f\) at degree \(d\) arises in this way from a unique
change function, namely \(\phi=(f-g)/2\). Thus, to count the rivals
of \(f\), we need only count the members of \(\mathcal T_d\) that
are compatible with \(f\). Let \(I_\phi(f)\) be 1 if \(\phi\) is
compatible with \(f\), and 0 otherwise. Then
\[
 |[f]_d|-1=\sum_{\phi\in\mathcal T_d}I_\phi(f).
\]
We have
\[
 \mathbb E I_\phi(f)=\Pr(\phi\text{ is compatible with }f)
 =2^{-w(\phi)}.
\]
The event \(D_n>d\) is precisely the event that \(f\) has at least
one rival at degree \(d\). Taking expectations in the expression
for \(|[f]_d|-1\), and applying Markov's inequality, we obtain
\begin{equation}\label{eq:expectation}
 \Pr(D_n>d)\le\mathbb E\bigl(|[f]_d|-1\bigr)
 =\sum_{\phi\in\mathcal T_d}2^{-w(\phi)}.
\end{equation}

\paragraph{A weighted count.}
We would now like to identify degrees \(d\) at which the sum
in~\eqref{eq:expectation} tends to zero. By fixing an ordering of
the \(N\) points of the cube, we can regard any real-valued function
\(v\) on the cube as a vector in \(\mathbb R^N\), with one coordinate
\(v(x)\) for each point \(x\). Writing
\[
 \|v\|^2=\sum_x v(x)^2,
\]
we have \(w(\phi)=\|\phi\|^2\) for each \(\phi\in\mathcal T_d\),
since each non-zero value of \(\phi\) is 1 or \(-1\).

Rather than estimate the sum in~\eqref{eq:expectation} directly, we
will obtain an upper bound to which we can apply an existing result
from lattice theory. Following an argument of Plasma AI~\cite{Plasma}
concerning a colouring problem for the cube (which we describe at
the end of this section), we allow arbitrary
integer coordinates, instead of restricting them to \(-1\), 0, and
1, while retaining the condition that all Fourier coefficients up
to degree \(d\) are zero. Let
\[
 \Lambda_d=\{v\in\mathbb Z^N:\Cvec(v)=0\}.
\]
Since \(\mathcal T_d\) does not contain the zero function, we have
\(\mathcal T_d\subseteq\Lambda_d\setminus\{0\}\), and hence
\[
 \sum_{\phi\in\mathcal T_d}2^{-w(\phi)}
 \le \sum_{v\in\Lambda_d\setminus\{0\}}2^{-\|v\|^2}.
\]
Although we have replaced a finite sum by an infinite one, the
advantage of doing so is that \(\Lambda_d\) is a lattice, and the
sum on the right is a Gaussian sum over this lattice. The reverse
Minkowski theorem of Regev and Stephens-Davidowitz~\cite{RSD}
enables us to bound such sums, provided we have suitable lower
bounds on the determinants of all the sublattices. We will use
this theorem to obtain a sufficient condition for the expected
number of rivals to tend to zero.

Recall from the proof of Proposition~\ref{prop:many} that, for
\(d<n/2\) and \(m=m_{n,d}\), the total weight \(W_m\) of the
distinct degree-\(d\) Chow vectors satisfies
\[
 W_m\leq\prod_{|S|\leq d}\bigl(3\cdot 2^{n/2-|S|}\bigr)
     =3^m2^{A_{n,d}}.
\]
The quantity \(A_{n,d}\) occurs again in the hypothesis of
Lemma~\ref{lem:weighted}. In fact, the factor \(2^{A_{n,d}}\) in our
bound on \(W_m\) is precisely the determinant of \(\Lambda_d\).
As we show at the end of Appendix~\ref{app:det}, for \(0\le d<n\),
\[
 \det\Lambda_d=\prod_{|S|\leq d}2^{n/2-|S|}=2^{A_{n,d}}.
\]

\begin{lemma}\label{lem:weighted}
Suppose that \(d=d(n)\) is an integer with \(0\le d<n\) and that
\[
                  \frac{A_{n,d}}N-\log_2 n\longrightarrow\infty.
\]
Then the expected number of rivals at degree \(d\) of a randomly
chosen Boolean function tends to zero.
\end{lemma}

\begin{proof}
We follow the argument of \emph{Actual two-colorings from stable
moment lattices}~\cite{Plasma}, deriving a quantitative estimate of
the Gaussian sum from the reverse Minkowski theorem of Regev and
Stephens-Davidowitz~\cite{RSD}.

\medskip\noindent
\emph{Obtaining the determinant bounds.}
We first relate \(\Lambda_d\) to a lattice for which we have the
required determinant bounds. An integer-valued function \(v\)
belongs to \(\Lambda_d\) precisely when all the terms occurring with
non-zero coefficients in its Fourier expansion have degree at least
\(d+1\). There are \(N-m_{n,d}\) Fourier monomials of degree at least
\(d+1\). These monomials are integer-valued functions belonging to
\(\Lambda_d\), are linearly independent, and span the real vector space
in which \(\Lambda_d\) lies. Thus, \(\Lambda_d\) has rank
\[
 M=N-m_{n,d}.
\]
Now, since \(x_i^2=1\) on the cube, we have
\(\chi_{[n]}\chi_S=\chi_{[n]\setminus S}\). Thus, multiplication by
\(\chi_{[n]}\) replaces each Fourier monomial of degree \(j\) by one
of degree \(n-j\). It therefore sends each function in \(\Lambda_d\)
to a function that takes integer values on the cube and whose Fourier
expansion contains only terms of degree at most \(k=n-d-1\).
Conversely, multiplying any such function by \(\chi_{[n]}\) gives
a member of \(\Lambda_d\). This establishes a bijection between
\(\Lambda_d\) and the lattice
\[
 L_{n,k}=\{v\in\mathbb Z^N:\deg v\le k\},
\]
where \(\deg v\) denotes the degree of \(v\) in its Fourier
expansion. Moreover, multiplication by \(\chi_{[n]}\) changes
only the signs of some coordinates of \(v\),
and therefore preserves lengths, angles, and volumes. In particular,
it preserves the determinants of sublattices.

By the symmetry of the binomial coefficients, we have
\[
 m_{n,k}=\sum_{j=0}^{n-d-1}\binom nj=\sum_{j=d+1}^{n}\binom nj=M.
\]
Similarly,
\[
 A_{n,k}=\frac n2\binom{n-1}{n-d-1}=\frac n2\binom{n-1}{d}=A_{n,d}.
\]
Recall that the determinant of a lattice of rank \(h\) is the
\(h\)-dimensional volume of the parallelepiped determined by any
basis of the lattice. We use the inequality in (1) of Plasma AI's
research note \emph{Semistability of integer Boolean polynomial
lattices}~\cite{Plasma}. In our notation, this states that, for
every sublattice \(P\) of \(L_{n,k}\) of positive rank \(h\),
\[
                (\det P)^{1/h}\ge 2^{A_{n,k}/m_{n,k}}.
\]
The note uses \(d\) and \(\ell\) for our \(n\) and \(k\), respectively,
and works on the cube \(\{0,1\}^n\). The change of variables
\(y_i=(1+x_i)/2\) preserves degree and simply permutes the coordinates
of the vectors of function values. The exponents agree since
\((n-k)\binom nk=n\binom{n-1}k\). We give a self-contained proof
of the inequality in Appendix~\ref{app:det}
(Theorem~\ref{thm:lattice}).

Since \(\Lambda_d\) and \(L_{n,k}\) are isometric, and since
\(m_{n,k}=M\) and \(A_{n,k}=A_{n,d}\), it follows that, on putting
\(\Delta=2^{A_{n,d}/M}\), we have
\[
                         \det P\ge\Delta^h
\]
for every sublattice \(P\) of \(\Lambda_d\) of positive rank \(h\).

\medskip\noindent
\emph{Scaling the lattice.}
The form of the reverse Minkowski theorem we will use requires every
positive-rank sublattice to have determinant at least 1. Since we have
established that every rank-\(h\) sublattice of \(\Lambda_d\) has
determinant at least \(\Delta^h\), we introduce the scaled lattice
\[
 L=\{v/\Delta:v\in\Lambda_d\}.
\]
Every positive-rank sublattice of \(L\) is obtained by scaling some
sublattice \(P\) of \(\Lambda_d\). If \(P\) has rank \(h\), this
scaling divides its \(h\)-dimensional volume by \(\Delta^h\).
Consequently, its determinant becomes
\[
 \frac{\det P}{\Delta^h}\ge1.
\]
We have thus established that every positive-rank sublattice of
\(L\) has determinant at least 1.

\medskip\noindent
\emph{Applying the reverse Minkowski theorem.}
Regarding \(L\) as a lattice in its \(M\)-dimensional real span,
the reverse Minkowski theorem of Regev and
Stephens-Davidowitz~\cite[Theorem~1.2 in the arXiv version]{RSD} gives
\[
 \sum_{z\in L}e^{-\pi\tau^2\|z\|^2}\le\frac32,
\]
where \(\tau=10(\log M+2)\), using their notation for the logarithm.
Only the order of magnitude of \(\tau\) will matter below.
Subtracting the contribution of the zero vector gives
\[
 \sum_{z\in L\setminus\{0\}}e^{-\pi\tau^2\|z\|^2}\le\frac12.
\]
Our original Gaussian sum can now be expressed in terms of the
scaled lattice \(L\). Every vector \(v\in\Lambda_d\) corresponds to
a unique vector \(z=v/\Delta\) in \(L\), and vice versa. Since
\(\|v\|^2=\Delta^2\|z\|^2\), we have
\[
 \begin{aligned}
 \sum_{v\in\Lambda_d\setminus\{0\}}2^{-\|v\|^2}
 &=\sum_{z\in L\setminus\{0\}}2^{-\Delta^2\|z\|^2}\\
 &=\sum_{z\in L\setminus\{0\}}e^{-\Delta^2(\ln2)\|z\|^2}.
 \end{aligned}
\]

\medskip\noindent
\emph{Obtaining a stronger bound.}
If \(\Delta^2\ln2\ge\pi\tau^2\), the reverse Minkowski theorem
gives an upper bound of \(1/2\) on this sum. However, we require
the sum to tend to zero. To obtain a stronger bound, observe that
every non-zero vector \(z\in L\) generates a rank-1 sublattice of
determinant \(\|z\|\). Since every positive-rank sublattice of
\(L\) has determinant at least 1, we therefore have \(\|z\|\ge1\)
for every non-zero vector \(z\in L\). Writing each weight as
\[
 e^{-\Delta^2(\ln2)\|z\|^2}
 =e^{-\pi\tau^2\|z\|^2}e^{-(\Delta^2\ln2-\pi\tau^2)\|z\|^2},
\]
we see that, provided \(\Delta^2\ln2\ge\pi\tau^2\), the second
factor is at most \(e^{-(\Delta^2\ln2-\pi\tau^2)}\), independently
of \(z\). Consequently,
\[
 \begin{aligned}
 \sum_{z\in L\setminus\{0\}}e^{-\Delta^2(\ln2)\|z\|^2}
 &\le e^{-(\Delta^2\ln2-\pi\tau^2)}
       \sum_{z\in L\setminus\{0\}}e^{-\pi\tau^2\|z\|^2}\\
 &\le\frac12e^{-(\Delta^2\ln2-\pi\tau^2)},
 \end{aligned}
\]
where the last inequality follows from the reverse Minkowski theorem.

\medskip\noindent
\emph{Using the hypothesis of the lemma.}
It therefore remains to show that \(\Delta^2\ln2-\pi\tau^2\) tends
to infinity. Recall that \(\Delta=2^{A_{n,d}/M}\). Since \(M\le N\)
and \(A_{n,d}>0\), we have, by the hypothesis of the lemma,
\[
 \frac{\Delta}{n}\ge2^{A_{n,d}/N-\log_2 n}\longrightarrow\infty.
\]
On the other hand, recall that \(\tau=10(\log M+2)\). Since
\(M\le N=2^n\), we have \(\tau=O(n)\). Consequently,
\(\tau=o(\Delta)\). Hence,
\[
 \Delta^2\ln2-\pi\tau^2=\Delta^2(\ln2-o(1))\longrightarrow\infty.
\]
In particular, the required inequality \(\Delta^2\ln2\ge\pi\tau^2\)
holds for all sufficiently large \(n\). Our earlier bound therefore
gives
\[
 \sum_{v\in\Lambda_d\setminus\{0\}}2^{-\|v\|^2}
 \le\frac12e^{-(\Delta^2\ln2-\pi\tau^2)}\longrightarrow0.
\]
The expected number of rivals is at most this lattice sum, and
therefore tends to zero, as claimed.
\end{proof}

\paragraph{Completion of the proof of Theorem~\ref{thm:A}.}
\pushQED{\qed}%
We now use Lemma~\ref{lem:weighted} to obtain an explicit upper
bound on the degree needed to determine almost every Boolean
function. To satisfy its hypothesis, it suffices to find a degree
\(d\) for which
\[
 \frac{A_{n,d}}N\sim c\log_2 n
\]
for some constant \(c>1\). Taking natural logarithms, we want
\(\ln(A_{n,d}/N)=\ln\ln n+\ln(c/\ln2)+o(1)\).
Recall from~\eqref{eq:local} that the leading terms in
\(\ln(A_{n,d}/N)\) are
\[
 \frac12\ln\frac n{8\pi}-\frac{2t^2}{n},
\]
where \(t=(n-1)/2-d\). Thus, we want \(2t^2/n\) to be
approximately \(\frac12\ln n-\ln\ln n\) minus a suitable
constant. We take this constant to be 2, for reasons we explain
below. The corresponding positive value of \(t\) is approximately
\(\frac12\sqrt{n(\ln n-2\ln\ln n-4)}\). Accordingly, for all
sufficiently large \(n\), let
\[
 u_n=\left\lceil\frac n2-\frac12
          \sqrt{n(\ln n-2\ln\ln n-4)}\right\rceil.
\]
We will show that \(\Pr(D_n>u_n)\to0\). Taking \(d=u_n\), we have
\[
 t=\frac{n-1}{2}-d
   =\tfrac12\sqrt{n(\ln n-2\ln\ln n-4)}+O(1),
\]
where the \(O(1)\) term accounts for rounding and the difference
between \((n-1)/2\) and \(n/2\). Since the term within the square
root is of order \(n\ln n\), squaring the expression for \(t\) gives
\[
 \frac{2t^2}{n}=\frac12\ln n-\ln\ln n-2
                   +O(\sqrt{\ln n/n}).
\]
Substituting this in~\eqref{eq:local}, we find that
\[
 \begin{aligned}
 \ln\frac{A_{n,u_n}}N
 &=\frac12\ln\frac n{8\pi}-\frac{2t^2}{n}
                 +O\left(\frac{(\ln n)^2}{n}\right)\\
 &=\ln\ln n+2-\frac12\ln(8\pi)+o(1).
 \end{aligned}
\]
Exponentiating gives
\[
 \frac{A_{n,u_n}}N\sim\frac{e^2\ln2}{\sqrt{8\pi}}\log_2 n.
\]
Our choice of the constant 2 in the expression for \(2t^2/n\)
(corresponding to the constant 4 in the definition of \(u_n\))
ensures that
\[
 c=\frac{e^2\ln2}{\sqrt{8\pi}}=1.0216\ldots>1.
\]
Consequently,
\[
 \frac{A_{n,u_n}}N-\log_2 n=(c-1+o(1))\log_2 n\longrightarrow\infty,
\]
as required by Lemma~\ref{lem:weighted}. The expected number of
rivals at degree \(u_n\) therefore tends to zero, and by~\eqref{eq:expectation},
\(\Pr(D_n>u_n)\to0\). We established in Section~\ref{sec:lower}
that \(\Pr(D_n\ge\ell_n)\to1\), so together these two results give
\begin{equation}\label{eq:location}
 \Pr(\ell_n\le D_n\le u_n)\longrightarrow1.
\end{equation}
By the definitions of \(\ell_n\) and \(u_n\), we have
\[
 \frac{n/2-\ell_n}{\sqrt{n\ln n}}\to\frac12,\qquad
 \frac{n/2-u_n}{\sqrt{n\ln n}}\to\frac12.
\]
With probability tending to 1, \((n/2-D_n)/\sqrt{n\ln n}\)
lies between these two quantities. This proves Theorem~\ref{thm:A}.
\popQED

\paragraph{A remark on the colouring problem.}
The colouring problem considered in~\cite{Plasma} is closely related to
the question with which we began this paper. Suppose that we wish to
colour the points of the cube red or blue in such a way that every
subset of the red points is uniquely determined, among subsets of the
red points, by its cardinality and vector sum, and similarly for the
blue points.

More generally, we ask whether the points of the cube can be coloured
with 2 colours so that, within each colour class, distinct subsets
have distinct sums of the vectors
\[
 (\chi_S(x):|S|\leq d).
\]
The problem described above corresponds to \(d=1\). In~\cite{Plasma},
the problem is formulated on \(\{0,1\}^n\), but the two formulations
are equivalent under the usual change of variables \(y_i=(1+x_i)/2\).

To see how the sum in~\eqref{eq:expectation} arises in this context,
suppose that \(B\) and \(C\) are distinct subsets of the same colour
class having the same sum of these vectors. On cancelling their common members,
we see that
\[
 \phi=\mathbf{1}_{B\setminus C}-\mathbf{1}_{C\setminus B}
\]
belongs to \(\mathcal T_d\) and has monochromatic support. Conversely,
any such function \(\phi\) gives two distinct subsets of the same
colour class with the same vector sum, namely the sets on which
\(\phi\) is \(1\) and \(-1\), respectively.

Thus the colouring fails to have the required property precisely
when the support of some \(\phi\in\mathcal T_d\) is monochromatic.
Suppose that the points are coloured independently and uniformly
at random. Of the \(2^{w(\phi)}\) equally likely colourings of the
support of a given \(\phi\in\mathcal T_d\), precisely 2 are
monochromatic, so the probability that this support is monochromatic
is \(2^{1-w(\phi)}\). Since \(\phi\) and \(-\phi\) have the same
support, we need count this event only once for each pair
\(\{\phi,-\phi\}\). Applying the union bound over these pairs
therefore gives an upper bound of
\[
 \sum_{\phi\in\mathcal T_d}2^{-w(\phi)}
\]
on the probability that the colouring fails to have the required
property. Under the hypothesis of Lemma~\ref{lem:weighted}, the
result of~\cite{Plasma} gives, for all sufficiently large \(n\), an
upper bound of \(1/2\) on this sum, establishing the existence of a
colouring of the required kind. Lemma~\ref{lem:weighted} shows that
the sum in fact tends to zero, so that almost every colouring has the
required property.

\Needspace{15\baselineskip}
\section{Concentration about the median}\label{sec:median}

Our bounds on the location of the determination degree were obtained
by counting Chow vectors and estimating the expected number of rivals.
For the concentration result we need neither count. Instead, we will
compare the determination degree of a function of \(n+1\) variables
with the determination degrees of its two restrictions obtained by
fixing the last variable. For a randomly chosen function these
restrictions are independent randomly chosen Boolean functions of
\(n\) variables. This will enable us to relate the probabilities
of determination at successive degrees and for successive numbers
of variables.

Suppose that we are given the Fourier coefficients of a Boolean
function up to degree \(d\), where \(d\geq1\). What information does this give us about
the Fourier coefficients of its two restrictions? As we will see, we
can recover the Fourier coefficients of each restriction separately
up to degree \(d-1\), whereas at degree \(d\) we are given only the sums
of corresponding coefficients. However, if one of the restrictions
is determined at degree \(d-1\), we can calculate its Fourier
coefficients of degree \(d\) and hence, by subtraction, obtain those
of the other restriction. This observation underlies the following lemma.

\begin{lemma}\label{lem:faces}
Let \(f_+\) and \(f_-\) be the restrictions of a Boolean function
\(f\) of \(n+1\) variables obtained by fixing its last coordinate
at \(1\) and \(-1\), respectively. Put
\[
 d_+=D_{\mathrm B}(f_+),\qquad
 d_-=D_{\mathrm B}(f_-),\qquad
 d_{\max}=\max\{d_+,d_-\}.
\]
Then
\[
 d_{\max}\leq D_{\mathrm B}(f)\leq d_{\max}+1.
\]
Furthermore, if \(d_+\ne d_-\), then \(D_{\mathrm B}(f)=d_{\max}\).

In particular, for \(f\) to be determined at degree \(d\),

\noindent\textup{(i)} it is \textup{necessary} that both \(f_+\) and
\(f_-\) be determined at degree \(d\), and

\noindent\textup{(ii)} for \(d\geq1\), it is \textup{sufficient} that
both \(f_+\) and \(f_-\) be determined at degree \(d\) and that at
least one of them be determined at degree \(d-1\).
\end{lemma}

\begin{proof}
Suppose we know the Chow vector of \(f\) up to some degree \(d\).
We will first establish which Fourier coefficients of the two
restrictions are specified by this information. Separating the
points of the cube according to the value of the last coordinate,
we have, for \(S\subseteq[n]\),
\[
 \begin{aligned}
 c_S(f)&=c_S(f_+)+c_S(f_-),\\
 c_{S\cup\{n+1\}}(f)&=c_S(f_+)-c_S(f_-).
 \end{aligned}
\]
In the first identity, the monomial \(\chi_S\) has the same value
at \((x,1)\) and \((x,-1)\). In the second, multiplication by
\(x_{n+1}\) changes the sign of the contribution from the face on
which this coordinate is \(-1\). It follows that, if \(|S|\leq d-1\),
both coefficients on the left are known, so we know both the sum
and the difference of \(c_S(f_+)\) and \(c_S(f_-)\), and hence we
know each of them. If \(|S|=d\), however, only their sum is given.

Suppose that \(d<d_{\max}\) and, without loss of generality, that
\(d<d_+\). Then \(f_+\) has a rival \(h\) at degree \(d\). Define
a Boolean function \(g\) of \(n+1\) variables by
\[
 g(x,1)=h(x),\qquad g(x,-1)=f_-(x).
\]
Since \(h\ne f_+\), we have \(g\ne f\). Now, \(c_S(h)=c_S(f_+)\)
for every \(S\subseteq[n]\) with \(|S|\leq d\). Applying the two
identities above to \(g\) and \(f\), we therefore have
\[
 \begin{aligned}
 c_S(g)&=c_S(h)+c_S(f_-)
 =c_S(f_+)+c_S(f_-)=c_S(f),\\
 c_{S\cup\{n+1\}}(g)&=c_S(h)-c_S(f_-)
 =c_S(f_+)-c_S(f_-)=c_{S\cup\{n+1\}}(f).
 \end{aligned}
\]
The first equality accounts for all Fourier coefficients of degree
at most \(d\) whose indexing sets do not contain \(n+1\), and the
second, applied to sets \(S\) with \(|S|\leq d-1\), accounts for
all those whose indexing sets do contain \(n+1\). Thus \(g\) is a
rival of \(f\) at degree \(d\). Since this holds for every
\(d<d_{\max}\), we have established that
\(D_{\mathrm B}(f)\geq d_{\max}\).

For the upper bound, we will first establish the sufficient condition
in (ii). Suppose that both restrictions are determined at degree
\(d\geq1\) and that, without loss of generality, \(f_+\) is determined
at degree \(d-1\). Let \(g\) be any Boolean function having the same
degree-\(d\) Chow vector as \(f\). We wish to show that \(g=f\).

By the observation at the beginning of the proof, the Fourier
coefficients up to degree \(d-1\) of the restrictions \(g_+\) and
\(g_-\) agree with those of \(f_+\) and \(f_-\), respectively.
Since \(f_+\) is determined at degree \(d-1\), it follows that
\(g_+=f_+\). In particular, these two functions have the same
Fourier coefficients also at degree \(d\). For any \(S\subseteq[n]\)
of cardinality \(d\), the first of our two identities therefore gives
\[
 c_S(g_-)=c_S(g)-c_S(g_+)
 =c_S(f)-c_S(f_+)=c_S(f_-).
\]
Thus \(g_-\) and \(f_-\) have the same Fourier coefficients up to
and including degree \(d\). Since \(f_-\) is determined at degree
\(d\), we have \(g_-=f_-\). Consequently, \(g=f\), establishing (ii).

Now, both restrictions are determined at degree \(d_{\max}\).
Taking \(d=d_{\max}+1\), we see that both conditions in (ii) are
satisfied, so
\[
 D_{\mathrm B}(f)\leq d_{\max}+1.
\]
Furthermore, if \(d_+\ne d_-\), then at least one of the restrictions
is determined at degree \(d_{\max}-1\). We can therefore apply (ii)
with \(d=d_{\max}\), giving \(D_{\mathrm B}(f)\leq d_{\max}\).
Combining this with the lower bound already established, we obtain
\[
 D_{\mathrm B}(f)=d_{\max}.\qedhere
\]
\end{proof}

Let \(F_n(d)=\Pr(D_n\le d)\), the probability that a randomly chosen
Boolean function of \(n\) variables is determined at degree \(d\).
We will use the necessary condition in Lemma~\ref{lem:faces}(i)
and the sufficient condition in Lemma~\ref{lem:faces}(ii) to
obtain, respectively, an upper bound on
\(F_{n+1}(d)\) and a lower bound on \(F_{n+1}(d+1)\), in terms of
probabilities of determination for functions of \(n\) variables.
We will then combine these bounds in an inductive argument to
establish the first inequality of Theorem~\ref{thm:B}, which
relates probabilities of determination at successive degrees for
a fixed number of variables.

The two opposite faces of the cube of dimension \(n+1\) comprise
disjoint sets of inputs. Since the values of the function at all
inputs are chosen independently, the two restrictions are independent,
each being uniformly distributed on \(\B\).
Writing \(a=F_n(d)\) and
\(b=F_n(d+1)\), we claim that
\begin{equation}\label{eq:recur}
 F_{n+1}(d)\le a^2,\qquad
 F_{n+1}(d+1)\ge 2ab-a^2.
\end{equation}
Using the necessary condition in Lemma~\ref{lem:faces}(i), we see
that, if the function is determined at degree \(d\), both its
restrictions must be determined at this degree. By independence,
the probability of this latter event is \(a^2\), giving the first
inequality.

Using the sufficient condition in Lemma~\ref{lem:faces}(ii), applied
at degree \(d+1\), we see that the whole function is determined at
degree \(d+1\) if both restrictions are determined at degree \(d+1\)
and at least one is determined at degree \(d\). By independence, the
probability that both restrictions are determined at degree \(d\)
is \(a^2\), and the probability that one is determined at degree \(d\)
and the other has determination degree exactly \(d+1\) is
\(2a(b-a)\), the factor of 2 accounting for which restriction is
determined at degree \(d\). These events are disjoint, so the
probability of the sufficient condition is \(a^2+2a(b-a)=2ab-a^2\),
establishing the second inequality.

\paragraph{Proof of Theorem~\ref{thm:B}.}
\pushQED{\qed}%
Each of the inequalities in~\eqref{eq:recur} relates probabilities
for two different numbers of variables. We will use the two
together to compare the probabilities of having a rival at
successive degrees, keeping the number of variables fixed.

In terms of \(F_n\), the first inequality in Theorem~\ref{thm:B}
states that
\[
 1-F_n(d+1)\leq\bigl(1-F_n(d)\bigr)^2.
\]
We prove this by induction on \(n\). For \(n=1\), the left-hand side
is zero for all \(d\geq0\), since the determination degree is at
most 1. Suppose the result holds for \(n\). With \(a\) and \(b\) as
above, the induction hypothesis gives
\[
 b\geq1-(1-a)^2=2a-a^2.
\]
The second inequality in~\eqref{eq:recur} therefore gives
\[
 \begin{aligned}
 F_{n+1}(d+1)
 &\geq2ab-a^2\\
 &\geq2a(2a-a^2)-a^2\\
 &=a^2(3-2a).
 \end{aligned}
\]
On the other hand, \(F_{n+1}(d)\leq a^2\) by the first inequality
in~\eqref{eq:recur}. Consequently,
\[
 \begin{aligned}
 1-F_{n+1}(d+1)
 &\leq1-a^2(3-2a)\\
 &\leq(1-a^2)^2\\
 &\leq\bigl(1-F_{n+1}(d)\bigr)^2,
 \end{aligned}
\]
the middle inequality following from the fact that
\[
 (1-a^2)^2-\bigl(1-a^2(3-2a)\bigr)=a^2(1-a)^2.
\]
This completes the induction.

\medskip
\noindent
The inequality we have proved will give the upper tail bound by
repeated squaring at successive degrees, keeping the number of
variables fixed. For the lower tail, we will use the first inequality
in~\eqref{eq:recur} to obtain a bound by repeated squaring, this time
keeping the degree fixed and varying the number of variables. To do
this, we will need to know how much the median can change when we
add a variable.

Recall that \(q_n\) is the least degree \(d\) for which
\(F_n(d)\geq1/2\). If \(d<q_n\), then, by the first inequality
in~\eqref{eq:recur},
\[
 F_{n+1}(d)\leq F_n(d)^2\leq F_n(d)<\frac12.
\]
Hence \(d<q_{n+1}\), and it follows that \(q_{n+1}\geq q_n\).
To obtain an upper bound on \(q_{n+1}\), take \(d=q_n\) in the
induction calculation above. Then \(a=F_n(q_n)\geq1/2\) and
\[
 F_{n+1}(q_n+1)\geq a^2(3-2a)\geq\frac12.
\]
Here we have used the fact that \(a^2(3-2a)\) is increasing on
\([0,1]\) and equals \(1/2\) at \(a=1/2\). Thus at least half
of the functions of \(n+1\) variables are determined at degree
\(q_n+1\), and so \(q_{n+1}\leq q_n+1\). We have proved that
\[
 q_{n+1}-q_n\in\{0,1\}.
\]

For the upper tail, we keep the number of variables \(n\) fixed.
Starting from \(1-F_n(q_n)\leq1/2\), each time we increase the degree
by 1 we can square the previous upper bound, by the first
inequality in Theorem~\ref{thm:B}. After \(r\) such steps we obtain
\[
 \begin{aligned}
 \Pr(D_n>q_n+r)
 &=1-F_n(q_n+r)\\
 &\leq\bigl(1-F_n(q_n)\bigr)^{2^r}\\
 &\leq2^{-2^r}.
 \end{aligned}
\]

For the lower tail, our aim is to bound
\[
 \Pr(D_n<q_n-r)=F_n(q_n-r-1).
\]
We may suppose that \(r<q_n\leq n\), since otherwise the event in
question is impossible. For \(r=0\), we have
\(F_n(q_n-1)<1/2\) by the definition of \(q_n\). For \(r\geq1\),
applying the first inequality in~\eqref{eq:recur} \(r\) times,
keeping the degree \(d\) fixed, gives
\[
 F_n(d)\leq F_{n-1}(d)^2\leq\cdots\leq F_{n-r}(d)^{2^r}.
\]
Taking \(d=q_n-r-1\), we see that, to establish the required lower
tail bound, it suffices to show that
\[
 F_{n-r}(q_n-r-1)<\frac12.
\]
Since the median can increase by at most 1 each time we add a
variable, we have
\[
 q_n\leq q_{n-r}+r,
\]
and hence \(q_n-r-1<q_{n-r}\). Thus the degree \(q_n-r-1\) is
strictly below the median determination degree for functions of
\(n-r\) variables, so fewer than half of these functions are
determined at this degree. Consequently,
\[
 \begin{aligned}
 \Pr(D_n<q_n-r)
 &=F_n(q_n-r-1)\\
 &\leq F_{n-r}(q_n-r-1)^{2^r}\\
 &<2^{-2^r}.
 \end{aligned}\qedhere
\]
\popQED

Although the median of \(D_n\) is asymptotic to \(n/2\), by
Theorem~\ref{thm:A}, the variance of \(D_n\) is bounded independently
of \(n\). Indeed, by Theorem~\ref{thm:B},
\[
 \begin{aligned}
 \operatorname{Var}(D_n)
 &=\operatorname{Var}(D_n-q_n)
 \leq\mathbb E[(D_n-q_n)^2]\\
 &=\sum_{r=1}^{n}r^2\Pr(|D_n-q_n|=r)\\
 &\leq\sum_{r=1}^{n}r^2\Pr(|D_n-q_n|>r-1)\\
 &\leq2\sum_{r=1}^{\infty}r^2\,2^{-2^{r-1}}<\infty.
 \end{aligned}
\]

\Needspace{12\baselineskip}
\paragraph{Where is the median?}
Theorem~\ref{thm:B} leaves open the question of how accurately we
can locate \(q_n\) itself. By~\eqref{eq:location}, the probabilities
that \(D_n<\ell_n\) and that \(D_n>u_n\) both tend to zero. Thus
\(\ell_n\le q_n\le u_n\) for all sufficiently large \(n\), by
the definition of the median. Rationalising the difference of the square roots in the definitions
of \(\ell_n\) and \(u_n\), we obtain
\[
 \begin{aligned}
 u_n-\ell_n&=\frac{\sqrt n}{2}\,
 \frac{2\ln\ln n+4-\ln(8\pi)}
 {\sqrt{\ln n-\ln(8\pi)}+\sqrt{\ln n-2\ln\ln n-4}}+O(1)\\
 &\sim\frac12\sqrt{\frac n{\ln n}}\,\ln\ln n,
 \end{aligned}
\]
where the \(O(1)\) term accounts for rounding to integers.
The width of this interval tends to infinity. This reflects our
uncertainty about the location of the median. Theorem~\ref{thm:B}
bounds the fluctuations about it uniformly in \(n\).

It is natural to ask how close the median is to the lower end of this
interval. Proposition~\ref{prop:many} shows that almost every Boolean
function has a rival at degree \(\ell_n-1\). Recall from
Section~\ref{sec:lower} that
\[
 R=N\sqrt{\frac{\ln n}{n}},
\]
where \(N=2^n\). By~\eqref{eq:round}, we have
\[
 A_{n,\ell_n-1}\leq N-(1-o(1))R
 \qquad\text{and}\qquad
 A_{n,\ell_n+1}\geq N+(1-o(1))R.
\]
Thus, on increasing the degree from \(\ell_n-1\) to \(\ell_n+1\),
the quantity \(2^{A_{n,d}}\), which arose in our count of the
possible Chow vectors in Section~\ref{sec:lower}, goes from being
very much smaller than the number of Boolean functions to being
very much larger.

Suppose we were to place each of the \(2^N\) Boolean functions
independently and uniformly in one of \(2^{\lceil A_{n,d}\rceil}\)
classes. In this hypothetical model, the expected number of other
functions in the class of a given function is
\[
 (2^N-1)2^{-\lceil A_{n,d}\rceil}.
\]
At degree \(d=\ell_n+1\), this is at most
\[
 2^{N-A_{n,d}}\leq 2^{-(1-o(1))R},
\]
which tends to zero. Thus, in this model, with probability tending
to 1, a function would be alone in its class.

At the intermediate degree \(\ell_n\), however, the rounding in
the definition of \(\ell_n\) matters. We have \(|t-s|\leq1/2\)
at this degree, so the calculation leading to~\eqref{eq:round}
also gives
\[
 |A_{n,\ell_n}-N|\leq(1+o(1))R.
\]
The main term \(2(s^2-t^2)/n\) in the estimate of
\(\ln(A_{n,d}/N)\) can have either sign, depending on the rounding,
so the estimate does not guarantee that \(A_{n,\ell_n}\) lies on
one side of \(N\).

Of course, the actual equivalence classes are determined by the
Fourier coefficients of the functions, and there is no reason to
suppose that the functions are distributed among these classes as
in our model. Nevertheless, these considerations suggest the
following question.

\begin{question}\label{ques:two-degrees}
Is it the case that
\[
 \Pr\bigl(D_n\in\{\ell_n,\ell_n+1\}\bigr)\longrightarrow1?
\]
\end{question}

By Proposition~\ref{prop:many}, this is equivalent to asking whether
almost every Boolean function is determined at degree \(\ell_n+1\).

\Needspace{12\baselineskip}
\appendix
\section{The determinant inequality}\label{app:det}

Recall that \(L_{n,k}\) is the lattice of integer-valued functions
on \(\cube\) of Fourier degree at most \(k\). Throughout this
appendix, by the degree of a function we mean the degree of its
Fourier expansion, as distinct from its threshold degree. As before,
\(m_{n,k}\) counts the subsets of \([n]\) of size at most \(k\).

We give a self-contained proof of the determinant inequality used in
Section~\ref{sec:upper}. This is equation~(1) in Plasma AI's
research note \emph{Semistability of integer Boolean polynomial
lattices}~\cite{Plasma}. We then calculate
\(\det L_{n,k}\) and explain its connection with the congruences
in Section~\ref{sec:lower}.

Since the main subject of this paper is the Fourier analysis of
Boolean functions, we have written the proof in some detail, with
the aim of making it accessible to readers who may be unfamiliar
with lattice theory.

Every subgroup \(P\) of \(\mathbb Z^m\) has a \emph{lattice basis},
that is, a set of linearly independent vectors \(b_1,\ldots,b_h\)
in \(P\) such that every member of \(P\) is an integer linear
combination of them. The number \(h\) is the \emph{rank} of \(P\)
and is the dimension of the real vector space \(\spn P\) spanned
by \(P\).

The \emph{determinant} of \(P\) is the \(h\)-dimensional Euclidean
volume of the parallelepiped generated by a lattice basis of \(P\).
This volume is measured in \(\spn P\) and is independent of the
choice of lattice basis. The zero lattice has rank 0 and we take
its determinant to be 1.

\begin{theorem}\label{thm:lattice}
Let \(0\le k\le n\). For every sublattice \(P\) of \(L_{n,k}\) of
positive rank \(h\),
\[
 \frac{\log_2\det P}{h}\ge
 \frac{A_{n,k}}{m_{n,k}}=
 \frac{1}{m_{n,k}}\sum_{\substack{S\subseteq[n]\\|S|\le k}}
                      \left(\frac n2-|S|\right).
\]
\end{theorem}

The \(m_{n,k}\) Fourier monomials \(\chi_S\) with \(|S|\le k\)
are integer-valued and form a basis of the real vector space of
functions of degree at most \(k\). Thus this space is precisely
\(\spn L_{n,k}\), and \(L_{n,k}\) has rank \(m_{n,k}\).

As we will show at the end of this appendix, \(\det L_{n,k}=2^{A_{n,k}}\).
The theorem therefore asserts that
\[
 (\det P)^{1/h}\geq(\det L_{n,k})^{1/m_{n,k}}.
\]
In other words, if we normalise the determinant of a lattice by
taking the \(h\)th root when its rank is \(h\), no non-zero
sublattice of \(L_{n,k}\) has a smaller normalised determinant than
\(L_{n,k}\) itself. This property is known as \emph{semistability}.

In~\cite{Plasma}, symmetry reduces the problem to sublattices
whose real spans are generated by Fourier monomials. A compression
argument involving finite quotient groups then reduces it to the
case in which the indexing sets are closed under taking subsets.

We avoid both reductions by restricting functions to opposite
faces, as in Section~\ref{sec:median}. This gives us a recursive
inequality for the determinant. We use this inequality to obtain,
by induction on \(n\), a lower bound on the logarithm of the
determinant in terms of a weighted sum. We then use a weighted
version of the comparison of mean set sizes in~\cite{Plasma}.

\Needspace{8\baselineskip}
\paragraph{The two restrictions.}
Let \(P\) be any sublattice of \(\mathbb Z^N\), of rank \(h\),
where \(N=2^n\). We allow \(P\) to be the zero lattice.
For \(n\ge1\), order the points of the cube by listing first those
with \(x_n=1\) and then those with \(x_n=-1\), using the same order
of the points of \(\{-1,1\}^{n-1}\) on each face. Each member of
\(P\) can therefore be written as a concatenation \((u,v)\) of two
vectors in \(\mathbb Z^{2^{n-1}}\), where \(u\) and \(v\) are its
restrictions to \(x_n=1\) and \(x_n=-1\), respectively.

As \((u,v)\) ranges over \(P\), let \(Q_+\) be the set of all
vectors \(u\) that occur, and let \(Q_-\) be the set of all vectors
\(v\) that occur. Thus
\[
 Q_+=\{u:(u,v)\in P\text{ for some }v\},\qquad
 Q_-=\{v:(u,v)\in P\text{ for some }u\}.
\]
We will also need the restrictions of those functions which vanish
on the opposite face. Put
\[
 K_+=\{u:(u,0)\in P\},\qquad K_-=\{v:(0,v)\in P\}.
\]
Since \(P\) is closed under addition and negation, so is each of
these four sets. They are therefore subgroups of
\(\mathbb Z^{2^{n-1}}\), and hence lattices, with
\(K_+\subseteq Q_+\) and \(K_-\subseteq Q_-\).

If the functions in \(P\) have degree at most \(k\), so do those
in \(Q_+\) and \(Q_-\). For \(K_+\) and \(K_-\), the bound drops
to \(k-1\). Indeed, \((u,0)\) is the function \((1+x_n)u/2\),
of degree \(1+\deg u\) if \(u\ne0\), since \(u\) does not involve
\(x_n\). The same argument applies to \((0,v)\). In particular,
if \(k=0\), then \(K_+=K_-=\{0\}\), since a constant function
which vanishes on one face vanishes everywhere.

Let \(u_1,\ldots,u_s\) be a lattice basis of \(Q_+\). By the
definition of \(Q_+\), for each \(i\) we can choose \(v_i\) such
that \((u_i,v_i)\in P\). Let \(y_1,\ldots,y_t\) be a lattice basis
of \(K_-\). We will show that
\[
 (u_1,v_1),\ldots,(u_s,v_s),(0,y_1),\ldots,(0,y_t)
\]
form a lattice basis of \(P\).

To see this, take any \((u,v)\in P\). Since \(u\in Q_+\), we can
write \(u=\sum_{i=1}^s a_i u_i\) for unique integers \(a_i\). Now
\[
 (u,v)-\sum_{i=1}^s a_i(u_i,v_i)
 =\left(0,v-\sum_{i=1}^s a_iv_i\right)\in P.
\]
Hence \(v-\sum_{i=1}^s a_iv_i\) belongs to \(K_-\), so
\[
 v-\sum_{i=1}^s a_iv_i=\sum_{j=1}^t b_jy_j
\]
for unique integers \(b_j\). Thus every member of \(P\) can be
expressed uniquely as an integer linear combination of the indicated
vectors.

To see directly that these vectors are linearly independent over
\(\mathbb R\), suppose that a real linear combination of them is
zero. Comparing first restrictions, we see that the coefficients
of the \((u_i,v_i)\) are all zero, since \(u_1,\ldots,u_s\) are
linearly independent. The coefficients of the \((0,y_j)\) must
then also be zero, by the linear independence of \(y_1,\ldots,y_t\).
We therefore have a lattice basis of \(P\).

It follows that \(h=s+t=\rk Q_++\rk K_-\). Interchanging the roles
of the two faces gives the second of the equalities
\[
 h=\rk Q_++\rk K_-=\rk Q_-+\rk K_+.
\]

\Needspace{15\baselineskip}
\paragraph{Comparing the determinants.}
Since the functions in the two lattices \(K_+\times\{0\}\) and
\(\{0\}\times K_-\) are supported on opposite faces of the cube,
every vector in one lattice is orthogonal to every vector in the
other. Take bases of the real vector spaces spanned by
\(K_+\times\{0\}\) and \(\{0\}\times K_-\), respectively. By
orthogonality, their union is linearly independent. To complete
this union to a basis of \(\spn P\), we need a further \(r\)
vectors, where, by the rank identities above,
\[
 r=h-\rk K_+-\rk K_-=\rk Q_+-\rk K_+=\rk Q_--\rk K_-.
\]
Thus \(r\) is the number of dimensions of \(\spn P\) still to be
accounted for once we have considered all the functions in \(P\)
supported on just one of the two faces. Each of these \(r\)
additional vectors will account for a factor of 2 in the following
inequality.

\begin{lemma}\label{lem:face-det}
With the above notation,
\[
 (\det P)^2\ge 2^r\det Q_+\det K_-\det Q_-\det K_+.
\]
\end{lemma}

\begin{proof}
We wish to show that
\[
 \frac{\det Q_+\det K_-}{\det P}\,
 \frac{\det Q_-\det K_+}{\det P}\le 2^{-r}.
\]
We will interpret each of the two ratios on the left as the factor
by which a linear map multiplies \(h\)-dimensional volumes.

Consider the first ratio. The two factors in the numerator suggest
that we should map \(\spn P\) into
\(\spn Q_+\times\spn K_-\), a space of dimension
\(\rk Q_++\rk K_-=h\). If \((u,v)\in\spn P\), then \(u\) already
belongs to \(\spn Q_+\). We therefore leave \(u\) unchanged and
project \(v\) orthogonally onto \(\spn K_-\). More precisely, let
\(\pi_-\) denote orthogonal projection onto \(\spn K_-\) and define
\(T_+\colon\spn P\to\mathbb R^N\) by
\[
 T_+(u,v)=(u,\pi_-(v)).
\]

By what factor does \(T_+\) multiply volumes? Take a basis of
\(\spn P\) and consider the parallelepiped it generates. The
ratio of the volume of its image under \(T_+\) to its original
volume is independent of the choice of basis. Indeed, any change
of basis amounts to taking certain linear combinations of the
basis vectors. By linearity of \(T_+\), we take the same linear
combinations of their images. Thus both volumes are multiplied
by the absolute value of the determinant of the change-of-basis
matrix. We will use the
lattice basis of \(P\) constructed earlier to calculate the ratio
exactly, and an orthonormal basis of \(\spn P\) to obtain an upper
bound on it.

The parallelepiped generated by our lattice basis of \(P\) has
volume \(\det P\). Since \(\pi_-(y_j)=y_j\) for each \(j\), the
image of this parallelepiped is generated by
\[
 (u_1,\pi_-(v_1)),\ldots,(u_s,\pi_-(v_s)),(0,y_1),\ldots,(0,y_t).
\]
Now \(\pi_-(v_i)\) belongs to \(\spn K_-\), of which
\(y_1,\ldots,y_t\) form a basis. So, for each \(i\), we can write
\[
 (0,\pi_-(v_i))=\sum_{j=1}^t c_{ij}(0,y_j)
\]
for some real numbers \(c_{ij}\). We can therefore subtract
\((0,\pi_-(v_i))\) from \((u_i,\pi_-(v_i))\) without changing the
volume of the image parallelepiped, since we are subtracting a
linear combination of the other generating vectors. The coefficients
need not be integers, since it is only the volume that we wish to
preserve.

We are left with
\[
 (u_1,0),\ldots,(u_s,0),(0,y_1),\ldots,(0,y_t).
\]
The first \(s\) vectors form a lattice basis of \(Q_+\times\{0\}\)
and the last \(t\) a lattice basis of \(\{0\}\times K_-\). The corresponding
parallelepipeds have volumes \(\det Q_+\) and \(\det K_-\).
Since they lie in orthogonal subspaces, the volume of the image
is the product \(\det Q_+\det K_-\). Thus
\(T_+\) multiplies volumes by \(\det Q_+\det K_-/\det P\).

We now choose the orthonormal basis which we will use to bound
this ratio. Apply the Gram--Schmidt orthonormalisation process to
lattice bases of \(K_+\times\{0\}\) and \(\{0\}\times K_-\) to
obtain orthonormal bases of the corresponding real vector spaces.
The resulting vectors need not themselves belong to the lattices.
Take first the orthonormal basis of \(\spn K_+\times\{0\}\) and
then that of \(\{0\}\times\spn K_-\). Since the two spaces are
orthogonal, we now have an orthonormal set of \(h-r\) vectors.
Complete this set to an orthonormal basis of \(\spn P\) by
adjoining \(r\) vectors \((p_i,q_i)\), \(1\le i\le r\).

What does \(T_+\) do to these basis vectors? It fixes the first
\(h-r\), since their second restrictions all belong to
\(\spn K_-\). On the other hand, each \((p_i,q_i)\) is orthogonal
to \(\{0\}\times\spn K_-\), so, for every \(y\in\spn K_-\),
\[
 \langle q_i,y\rangle=\langle(p_i,q_i),(0,y)\rangle=0.
\]
Hence \(\pi_-(q_i)=0\), and \(T_+(p_i,q_i)=(p_i,0)\).

The parallelepiped generated by this orthonormal basis has volume 1,
so its image under \(T_+\) has volume
\(\det Q_+\det K_-/\det P\), the factor calculated above.
The first \(h-r\) images have length 1
and the remaining images have lengths
\(\|p_1\|,\ldots,\|p_r\|\). By Hadamard's inequality, the volume
of a parallelepiped is at most the product of the lengths of its
generating vectors. Hence
\[
 \frac{\det Q_+\det K_-}{\det P}\le\prod_{i=1}^r\|p_i\|.
\]

For the second ratio, let \(\pi_+\) denote orthogonal projection
onto \(\spn K_+\) and put
\[
 T_-(u,v)=(\pi_+(u),v).
\]
Interchanging the faces in the argument above, we now choose
vectors in \(P\) whose second restrictions form a lattice basis
of \(Q_-\), and adjoin a lattice basis of \(K_+\times\{0\}\).
Thus \(T_-\) multiplies volumes by \(\det Q_-\det K_+/\det P\).
Using the \emph{same} orthonormal basis as for \(T_+\), we see
that \(T_-\) fixes the first \(h-r\) vectors and sends each
\((p_i,q_i)\) to \((0,q_i)\). We therefore obtain
\[
 \frac{\det Q_-\det K_+}{\det P}\le\prod_{i=1}^r\|q_i\|.
\]

We can now see why it was important to use the same orthonormal
basis for the two estimates. The vectors \(p_i\) and \(q_i\) are
the two restrictions of a single unit vector and occupy disjoint
sets of coordinates. Thus
\(\|p_i\|^2+\|q_i\|^2=\|(p_i,q_i)\|^2=1\). The
arithmetic--geometric mean inequality therefore gives
\[
 \|p_i\|\|q_i\|\le\frac{\|p_i\|^2+\|q_i\|^2}{2}=\frac12.
\]
Multiplying the two bounds therefore gives
\[
 \frac{\det Q_+\det K_-\det Q_-\det K_+}{(\det P)^2}
 \le \prod_{i=1}^r\|p_i\|\|q_i\|\le 2^{-r},
\]
as required.
\end{proof}

\Needspace{11\baselineskip}
\paragraph{Proof of Theorem~\ref{thm:lattice}.}
\pushQED{\qed}%
The right-hand side of the inequality in Theorem~\ref{thm:lattice}
is the average of \(n/2-|S|\) over the \(m_{n,k}\) subsets \(S\)
of \([n]\) of size at most \(k\).

We will assign a non-negative weight \(w_P(S)\) to each subset
\(S\) of \([n]\). The weights will add up to the rank \(h\) of \(P\)
and, when \(P\subseteq L_{n,k}\), will vanish for \(|S|>k\).
Our aim is to show that
\[
 \frac{\log_2\det P}{h}
 \ge \frac1h\sum_{\substack{S\subseteq[n]\\|S|\le k}}
       \left(\frac n2-|S|\right)w_P(S)
 \ge \frac{A_{n,k}}{m_{n,k}}.
\]
The first inequality will follow from Lemma~\ref{lem:face-det}.
To establish the second, we will show that deleting an element
from a set cannot decrease its weight, and use this to compare the
weighted average with the ordinary average.

We begin by considering an arbitrary sublattice \(P\) of
\(\mathbb Z^{2^n}\), of rank \(h\), allowing for the possibility
that \(h=0\).

\medskip\noindent
\emph{The determinant inequality and the rank identity.}
Taking logarithms to base 2 in Lemma~\ref{lem:face-det} and
dividing by 2, we obtain, for \(n\ge1\),
\begin{equation}\label{eq:log-faces}
 \log_2\det P\ge\frac r2+
 \frac12\sum_{\sigma\in\{+,-\}}
 \bigl(\log_2\det Q_\sigma+\log_2\det K_\sigma\bigr).
\end{equation}
Recall also that
\[
 \rk P=\rk Q_++\rk K_-=\rk Q_-+\rk K_+.
\]
Adding these two expressions for the rank of \(P\) and dividing
by 2 gives
\begin{equation}\label{eq:rank-faces}
 \rk P=\frac12\sum_{\sigma\in\{+,-\}}
 \bigl(\rk Q_\sigma+\rk K_\sigma\bigr).
\end{equation}
Notice that in both~\eqref{eq:log-faces} and~\eqref{eq:rank-faces}
we add the contributions from \(Q_\sigma\) and \(K_\sigma\) for
each choice of face, and average over the two choices of face.

Each of the four lattices on the right-hand sides of
\eqref{eq:log-faces} and~\eqref{eq:rank-faces} is itself a lattice
of integer-valued functions of \(n-1\) variables. We can therefore
apply the same construction to each of these lattices, and continue
in this way until no variables remain.

\medskip\noindent
\emph{Assigning weights to sets.}
Consider what is involved in specifying one particular sequence
of restrictions, dealing with the variables in the order
\(x_n,\ldots,x_1\).

At each step we have to specify two things.
First, which of the two faces do we restrict to? Secondly, having
chosen the face, do we pass to the corresponding lattice \(Q\)
or to the corresponding lattice \(K\)?

Suppose that, when we come to eliminate the variable \(x_i\), we
restrict to the face \(x_i=\varepsilon_i\), where \(\varepsilon_i\)
is either 1 or \(-1\). Our choices of face are therefore specified
by a point \(\varepsilon=(\varepsilon_1,\ldots,\varepsilon_n)\)
of the cube.

Even when all these choices have been made, we still have to
decide, at each step, whether to pass to \(Q_{\varepsilon_i}\)
or to \(K_{\varepsilon_i}\). Here the subscripts 1 and \(-1\)
stand for \(+\) and \(-\), respectively. Let \(S\) be the set of
indices \(i\) for which we pass to \(K_{\varepsilon_i}\).

When we come to eliminate \(x_i\), it is the last of the remaining
variables \(x_1,\ldots,x_i\). We can therefore apply the definitions
of \(Q_\pm\) and \(K_\pm\) to the \emph{current} lattice, passing to
\[
 \begin{cases}
 K_{\varepsilon_i}&\text{if }i\in S,\\
 Q_{\varepsilon_i}&\text{if }i\notin S.
 \end{cases}
\]
In other words, we impose the additional requirement that the
function vanish on the opposite face \(x_i=-\varepsilon_i\)
precisely when \(i\in S\).

Together, \(\varepsilon\) and \(S\) specify completely a sequence
of restrictions. After all the variables have been eliminated, we
obtain a subgroup of \(\mathbb Z\), since each function now has
just one value. If \(n=0\), the lattice \(P\) itself is already a
subgroup of \(\mathbb Z\).

Let \(\rho_P(S,\varepsilon)\) denote the rank of the final subgroup
obtained when we start with \(P\) and make the choices specified
by \(S\) and \(\varepsilon\). This rank is 0 or 1 according as the
subgroup is zero or non-zero.

For each \(S\subseteq[n]\), we define its weight to be the average
of these ranks over all choices of \(\varepsilon\). Thus
\begin{equation}\label{eq:weight-rank}
 w_P(S)=\frac1{2^n}\sum_{\varepsilon\in\cube}\rho_P(S,\varepsilon).
\end{equation}
Equivalently, \(w_P(S)\) is the proportion of the \(2^n\) choices
of \(\varepsilon\) for which the final subgroup is non-zero.
In particular, \(0\le w_P(S)\le1\).

When \(S=\emptyset\), we pass to a \(Q\) lattice at
every step. We simply fix the variables one at a time, so that
the final subgroup is
\[
 \{f(\varepsilon):f\in P\}.
\]
Its rank is 0 if every member of \(P\) vanishes at \(\varepsilon\)
and 1 otherwise. Thus \(w_P(\emptyset)\) is the proportion of
points of the cube at which some member of \(P\) is non-zero.

When \(S\) is non-empty, we impose an additional requirement at
each step corresponding to an index \(i\in S\). Before restricting
to the face \(x_i=\varepsilon_i\), we retain only those functions
in the current lattice which vanish identically on the opposite
face \(x_i=-\varepsilon_i\). Consequently, the final subgroup may
be a proper subgroup of \(\{f(\varepsilon):f\in P\}\).

\medskip\noindent
\emph{Recursive identities for the weights.}
We now express the weights associated with \(P\) in terms of those
associated with \(Q_+,Q_-,K_+\) and \(K_-\).

Suppose that \(n\ge1\) and let \(T\subseteq[n-1]\). Consider first
the procedure defining \(w_P(T)\). Since \(n\notin T\), at the
step corresponding to \(x_n\) we pass from \(P\) to
\(Q_{\varepsilon_n}\). The remaining \(n-1\) steps are precisely
those specified by \(T\) and
\(\varepsilon'=(\varepsilon_1,\ldots,\varepsilon_{n-1})\),
starting with the lattice \(Q_{\varepsilon_n}\). Hence
\[
 \rho_P(T,\varepsilon)=
 \rho_{Q_{\varepsilon_n}}(T,\varepsilon').
\]
For \(T\cup\{n\}\), the only difference is that at the step
corresponding to \(x_n\) we pass to \(K_{\varepsilon_n}\).
Splitting the average in~\eqref{eq:weight-rank} according to
whether \(\varepsilon_n\) is 1 or \(-1\), we therefore obtain
\begin{equation}\label{eq:weight-faces}
 \begin{aligned}
 w_P(T)&=\frac12\bigl(w_{Q_+}(T)+w_{Q_-}(T)\bigr),\\
 w_P(T\cup\{n\})&=\frac12\bigl(w_{K_+}(T)+w_{K_-}(T)\bigr).
 \end{aligned}
\end{equation}

\medskip\noindent
\emph{The rank.}
We first use~\eqref{eq:weight-faces} to show that the weights
associated with any lattice sum to its rank. That is,
\begin{equation}\label{eq:weight-sum}
 \sum_{S\subseteq[n]}w_P(S)=\rk P.
\end{equation}
We proceed by induction on \(n\). When \(n=0\), the only weight
is \(w_P(\emptyset)=\rk P\).

Suppose that \(n\ge1\) and that~\eqref{eq:weight-sum} holds for
every sublattice of \(\mathbb Z^{2^{n-1}}\). Partitioning the subsets
of \([n]\) according to whether or not they contain \(n\), and
using~\eqref{eq:weight-faces}, we obtain
\[
 \begin{aligned}
 \sum_{S\subseteq[n]}w_P(S)
 &=\sum_{T\subseteq[n-1]}\bigl(w_P(T)+w_P(T\cup\{n\})\bigr)\\
 &=\frac12\sum_{\sigma\in\{+,-\}}\sum_{T\subseteq[n-1]}
       \bigl(w_{Q_\sigma}(T)+w_{K_\sigma}(T)\bigr)\\
 &=\frac12\sum_{\sigma\in\{+,-\}}\bigl(\rk Q_\sigma+\rk K_\sigma\bigr)\\
 &=\rk P,
 \end{aligned}
\]
where the penultimate equality follows from the induction hypothesis
and the last from~\eqref{eq:rank-faces}. This proves~\eqref{eq:weight-sum}.

\Needspace{10\baselineskip}
\medskip\noindent
\emph{The determinant.}
For any sublattice \(P\) of \(\mathbb Z^{2^n}\), let
\[
 F(P)=\sum_{S\subseteq[n]}\left(\frac n2-|S|\right)w_P(S).
\]
Here \(n\) is the dimension of the cube on which the functions in \(P\)
are defined.
In particular, when evaluating \(F(Q_\sigma)\) or \(F(K_\sigma)\),
we use \(n-1\) in place of \(n\).

We will show that
\begin{equation}\label{eq:weighted-det}
 \log_2\det P\ge F(P).
\end{equation}
Recall from~\eqref{eq:log-faces} that, for \(n\ge1\),
\[
 \log_2\det P\ge\frac r2+
 \frac12\sum_{\sigma\in\{+,-\}}
 \bigl(\log_2\det Q_\sigma+\log_2\det K_\sigma\bigr).
\]
The key observation is that \(F\) satisfies the corresponding equality,
\begin{equation}\label{eq:F-faces}
 F(P)=\frac r2+\frac12\sum_{\sigma\in\{+,-\}}
 \bigl(F(Q_\sigma)+F(K_\sigma)\bigr).
\end{equation}
Once we have established~\eqref{eq:F-faces},
inequality~\eqref{eq:weighted-det} will follow immediately by
induction on \(n\).

To prove~\eqref{eq:F-faces}, we again partition the subsets of
\([n]\) according to whether or not they contain \(n\).
Using~\eqref{eq:weight-faces}, we obtain
\[
 \begin{aligned}
 F(P)
 ={}&\frac12\sum_{\sigma\in\{+,-\}}\sum_{T\subseteq[n-1]}
 \left(\frac n2-|T|\right)w_{Q_\sigma}(T)\\
 &+\frac12\sum_{\sigma\in\{+,-\}}\sum_{T\subseteq[n-1]}
 \left(\frac n2-|T|-1\right)w_{K_\sigma}(T).
 \end{aligned}
\]
We now compare the coefficients in these two sums with those
occurring in the definitions of \(F(Q_\sigma)\) and \(F(K_\sigma)\).
We have
\[
 \begin{aligned}
 \frac n2-|T|&=\left(\frac{n-1}{2}-|T|\right)+\frac12,\\
 \frac n2-|T|-1&=\left(\frac{n-1}{2}-|T|\right)-\frac12.
 \end{aligned}
\]
Thus the coefficient in the first sum exceeds the corresponding
coefficient in \(F(Q_\sigma)\) by \(1/2\), while that in the second
sum is less than the corresponding coefficient in \(F(K_\sigma)\)
by \(1/2\).

Since the weights associated with each lattice sum to its rank,
it follows from~\eqref{eq:weight-sum} that
\[
 \begin{aligned}
 F(P)=\frac12\sum_{\sigma\in\{+,-\}}\Bigl[&
 \bigl(F(Q_\sigma)+\tfrac12\rk Q_\sigma\bigr)\\
 &+\bigl(F(K_\sigma)-\tfrac12\rk K_\sigma\bigr)\Bigr].
 \end{aligned}
\]
But \(\rk Q_\sigma-\rk K_\sigma=r\) for either choice of
\(\sigma\). The contribution from the rank terms is therefore
\[
 \frac14\sum_{\sigma\in\{+,-\}}\bigl(\rk Q_\sigma-\rk K_\sigma\bigr)
 =\frac14(r+r)=\frac r2.
\]
This establishes~\eqref{eq:F-faces}.

\Needspace{12\baselineskip}
We can now prove~\eqref{eq:weighted-det} by induction on \(n\).
When \(n=0\), the only set is \(\emptyset\), whose coefficient is
zero, so \(F(P)=0\). Since every subgroup of \(\mathbb Z\) has
determinant at least 1, the result follows.

Suppose that \(n\ge1\) and that
\[
 \log_2\det L\ge F(L)
\]
for every sublattice \(L\) of \(\mathbb Z^{2^{n-1}}\).

In particular, the induction hypothesis applies to each of
\(Q_+,Q_-,K_+\) and \(K_-\). Hence
\[
 \begin{aligned}
 \log_2\det P
 &\ge\frac r2+\frac12\sum_{\sigma\in\{+,-\}}
 \bigl(\log_2\det Q_\sigma+\log_2\det K_\sigma\bigr)\\
 &\ge\frac r2+\frac12\sum_{\sigma\in\{+,-\}}
 \bigl(F(Q_\sigma)+F(K_\sigma)\bigr)\\
 &=F(P),
 \end{aligned}
\]
where the first inequality is~\eqref{eq:log-faces} and the final
equality is~\eqref{eq:F-faces}. This completes the induction.

\medskip\noindent
\emph{The degree bound.}
Suppose now that \(P\subseteq L_{n,k}\) has positive rank \(h\).

As we observed earlier, each passage to a \(K\) lattice reduces the
degree bound by one. After \(k\) such passages, only constant
functions remain, and the only constant function which vanishes on
a face is the zero function.

Thus, if \(|S|>k\), the final subgroup is zero for every choice of
\(\varepsilon\), so that \(w_P(S)=0\). It follows
from~\eqref{eq:weight-sum} that
\[
 \sum_{\substack{S\subseteq[n]\\|S|\le k}}w_P(S)=h.
\]
In particular, when \(P=L_{n,k}\), the weights in this sum add up
to \(m_{n,k}\), since this is the rank of \(L_{n,k}\). But there
are precisely \(m_{n,k}\) terms in the sum, each at most 1.
Consequently,
\[
 w_{L_{n,k}}(S)=1\qquad\text{whenever }|S|\le k.
\]
Thus \(F(L_{n,k})=A_{n,k}\). Since we will show at the end of
this appendix that \(\det L_{n,k}=2^{A_{n,k}}\), equality holds
in~\eqref{eq:weighted-det} when \(P=L_{n,k}\).

For an arbitrary sublattice \(P\) of \(L_{n,k}\) of positive rank
\(h\), we have now established, by~\eqref{eq:weighted-det}, that
\[
 \frac{\log_2\det P}{h}
 \ge\frac1h\sum_{\substack{S\subseteq[n]\\|S|\le k}}
 \left(\frac n2-|S|\right)w_P(S).
\]
This is the first of the two inequalities stated at the beginning
of the proof. It remains to show that the weighted average on the
right is at least the ordinary average of the same quantities.

\medskip\noindent
\emph{Monotonicity of the weights.}
Since \(n/2-|S|\) decreases as the size of \(S\) increases, the
following property of the weights will be useful. Deleting an
element from a set cannot decrease its weight. That is, if
\(i\in S\), then
\begin{equation}\label{eq:weight-monotone}
 w_P(S)\le w_P(S\setminus\{i\}).
\end{equation}
To see this, compare the procedures for \(S\) and \(S\setminus\{i\}\),
using the \emph{same} point \(\varepsilon\).

They agree until we come to \(x_i\). At that step we replace
\(K_{\varepsilon_i}\) by \(Q_{\varepsilon_i}\), which contains it.
At each subsequent step, every restriction available from the
smaller lattice is still available from the larger one, even if
we require vanishing on the opposite face.

Thus the final subgroup for \(S\) is contained in that for
\(S\setminus\{i\}\). It follows that
\[
 \rho_P(S,\varepsilon)\le\rho_P(S\setminus\{i\},\varepsilon).
\]
Averaging over \(\varepsilon\) gives~\eqref{eq:weight-monotone}.

\Needspace{9\baselineskip}
\medskip\noindent
\emph{Comparing mean set sizes.}
Let \(\mu\) be the mean size of a subset of \([n]\) of size at
most \(k\). Thus
\[
 \mu=\frac1{m_{n,k}}\sum_{j=0}^k j\binom nj
 \qquad\text{and}\qquad
 \frac{A_{n,k}}{m_{n,k}}=\frac n2-\mu.
\]
It therefore suffices to show that the weighted mean size of
these subsets is at most \(\mu\), that is,
\[
 \frac1h\sum_{\substack{S\subseteq[n]\\|S|\le k}}|S|w_P(S)\le\mu.
\]

For \(0\le j\le k\), let \(p_j\) be the average weight of a
\(j\)-element subset of \([n]\), so that
\[
 p_j=\frac{1}{\binom nj}
 \sum_{\substack{S\subseteq[n]\\|S|=j}}w_P(S).
\]
We claim that \(p_j\) is non-increasing in \(j\).
Indeed, for \(0\le j<k\), choose a \((j+1)\)-element subset of
\([n]\) uniformly at random and delete a uniformly chosen element
of it. Each \(j\)-element set can be obtained in precisely
\(n-j\) ways, one for each possible deleted element. Thus the
resulting set is uniformly distributed over the \(j\)-element
subsets of \([n]\). By~\eqref{eq:weight-monotone}, its weight is
at least that of the original set. Taking averages gives
\(p_j\ge p_{j+1}\).

Since \(0\le\mu\le k\), we have \(0\le\lfloor\mu\rfloor\le k\),
so \(p_{\lfloor\mu\rfloor}\) is well defined. If \(j\le\mu\), then
\[
 p_j\ge p_{\lfloor\mu\rfloor}\qquad\text{and}\qquad j-\mu\le0.
\]
If \(j>\mu\), both inequalities are reversed. In either case,
\[
 (j-\mu)p_j\le(j-\mu)p_{\lfloor\mu\rfloor}.
\]
Consequently,
\[
 \begin{aligned}
 \sum_{\substack{S\subseteq[n]\\|S|\le k}}(|S|-\mu)w_P(S)
 &=\sum_{j=0}^k(j-\mu)\binom nj p_j\\
 &\le p_{\lfloor\mu\rfloor}\sum_{j=0}^k(j-\mu)\binom nj\\
 &=0,
 \end{aligned}
\]
where the last equality follows from the definition of \(\mu\).
Since the weights add up to \(h\), we have therefore shown that
\[
 \sum_{\substack{S\subseteq[n]\\|S|\le k}}|S|w_P(S)\le h\mu,
\]
as required.

Our lower bound on the logarithm of the determinant now gives
\[
 \begin{aligned}
 \frac{\log_2\det P}{h}
 &\ge\frac n2-\frac1h
 \sum_{\substack{S\subseteq[n]\\|S|\le k}}|S|w_P(S)\\
 &\ge\frac n2-\mu\\
 &=\frac{A_{n,k}}{m_{n,k}}.
 \end{aligned}\qedhere
\]
\popQED

\Needspace{9\baselineskip}
\paragraph{Why does \(A_{n,d}\) occur in both counts?}
We will calculate \(\det L_{n,k}\) directly by finding a lattice
basis. The product which we expanded in deriving the
congruence~\eqref{eq:cong} suggests which functions to use.

For \(S\subseteq[n]\), let
\[
 b_S(x)=2^{-|S|}\prod_{i\in S}(1+x_i).
\]
Thus \(b_S(x)\) is 1 if \(x_i=1\) for every
\(i\in S\), and is 0 otherwise. Expanding the product, we obtain
\[
 b_S=2^{-|S|}\sum_{T\subseteq S}\chi_T.
\]
In particular, \(b_S\) belongs to \(L_{n,k}\) whenever \(|S|\le k\).
If we order the sets of size at most \(k\) by increasing cardinality,
the matrix expressing the \(b_S\) in terms of the Fourier monomials
is triangular, with non-zero diagonal entries \(2^{-|S|}\). Hence
the \(m_{n,k}\) functions \(b_S\) are linearly independent and so
form a basis of the \(m_{n,k}\)-dimensional real vector space of
functions of degree at most \(k\).

It remains to show that, if \(v\in L_{n,k}\) and we write
\(v=\sum_{|S|\le k}a_S b_S\), then the coefficients \(a_S\) are
integers. For \(T\subseteq[n]\) with \(|T|\le k\), let \(x_T\)
be the point of the cube whose positive coordinates are precisely
those indexed by \(T\). Since \(b_S(x_T)=1\) if and only if
\(S\subseteq T\), we have
\[
 v(x_T)=\sum_{S\subseteq T}a_S.
\]
Now \(a_\emptyset=v(x_\emptyset)\) is an integer and, since
\[
 a_T=v(x_T)-\sum_{S\subsetneq T}a_S,
\]
it follows by induction on \(|T|\) that each \(a_T\) is an integer.
This is simply M\"obius inversion on the Boolean lattice.

Thus the \(b_S\) with \(|S|\le k\) form a lattice basis of \(L_{n,k}\).
Since the matrix expressing the \(b_S\) in the Fourier monomial basis
is triangular, its determinant is \(\prod_{|S|\le k}2^{-|S|}\).
The parallelepiped generated by the \(b_S\) therefore has volume
equal to that of the Fourier monomial parallelepiped, multiplied by
the absolute value of this determinant. The Fourier monomials are
orthogonal, each with length \(\sqrt N\), so their parallelepiped
has volume \((\sqrt N)^{m_{n,k}}\). Since the \(b_S\) form a lattice
basis of \(L_{n,k}\), we obtain
\[
 \det L_{n,k}=(\sqrt N)^{m_{n,k}}\prod_{|S|\le k}2^{-|S|}
             =\prod_{|S|\le k}\frac{\sqrt N}{2^{|S|}}.
\]
There are \(\binom nj\) sets \(S\) of size \(j\), and \(N=2^n\).
Hence
\[
 \prod_{|S|\le k}\frac{\sqrt N}{2^{|S|}}
 =2^{\sum_{j=0}^k(n/2-j)\binom nj}
 =2^{A_{n,k}},
\]
where the last equality follows from the first equality
in~\eqref{eq:A}, with \(d=k\).
In particular, equality holds in Theorem~\ref{thm:lattice} when
\(P=L_{n,k}\).

Now \(2^{|S|}b_S(x)\) is precisely the product which gave rise to
the modulus \(2^{|S|+1}\) in~\eqref{eq:cong}. In the proof of
Proposition~\ref{prop:many}, this modulus gave us the
degree-dependent part of the factor \(3\cdot 2^{n/2-|S|}\) in
our bound on \(W_m\). This was \(2\sqrt N/2^{|S|+1}\), which is
precisely the factor \(\sqrt N/2^{|S|}\) contributed by \(b_S\) to
the determinant. Taking \(k=d\), where
\(0\le d<n\), we obtain
\[
 \prod_{|S|\le d}\frac{2\sqrt N}{2^{|S|+1}}
 =\det L_{n,d}=2^{A_{n,d}}=\det\Lambda_d.
\]
The last equality follows since \(\Lambda_d\) is isometric to
\(L_{n,n-d-1}\) and \(A_{n,n-d-1}=A_{n,d}\). Thus the factor
\(\Delta\) by which we divided the vectors of \(\Lambda_d\) in
the proof of Lemma~\ref{lem:weighted} is the \(M\)th root of
this product, where \(M=N-m_{n,d}\) is the rank of \(\Lambda_d\).

\Needspace{9\baselineskip}
\section*{Declaration of generative AI use}

I used large language models in developing the mathematical arguments
and writing this paper. I have been a member of OpenAI's ChatGPT for
Academic Researchers programme since November 2026, and I gratefully
acknowledge the additional access to ChatGPT provided through that
programme.

I worked interactively with OpenAI's ChatGPT and Anthropic's Claude.
Both I and the AI systems proposed, tested, corrected, and refined
mathematical arguments and their exposition. The weighted counting
argument in the proof of Proposition~\ref{prop:many}, for example,
emerged from this process, in which several alternative approaches
were explored and assessed. I used these systems to assist with
literature research, and I also used Google's Gemini to review the
proofs and the exposition.

Since the determinant inequality needed in Section~\ref{sec:upper} is
established in an unrefereed research note, I asked ChatGPT, as a check
on the result, to develop an alternative, self-contained proof.
I have checked the proof in detail and substantially revised and rewritten it, with the assistance of ChatGPT, Claude, Gemini
and Microsoft's Copilot.

I take full responsibility for the contents of this paper.

\Needspace{12\baselineskip}
\begingroup
\fontsize{9.3}{10.25}\selectfont

\endgroup
\end{document}